\documentclass[11pt,letterpaper]{article}
\usepackage[margin=1.08in]{geometry}
\usepackage{amsmath,amssymb,amsthm,booktabs}
\usepackage{xcolor}
\usepackage{microtype}
\definecolor{navy}{RGB}{23,58,102}
\usepackage[colorlinks=true,linkcolor=navy,citecolor=navy,urlcolor=navy,
  pdfencoding=auto,psdextra]{hyperref}
\hypersetup{pdfauthor={Zhihao Yao and Sichao Liu},pdftitle={Polynomial-Time Decoding of Deterministic Connectivity Sketches under Arbitrary Valid Edge Deletions}}
\newcounter{algorithmcounter}
\newtheorem{theorem}{Theorem}[section]
\newtheorem{lemma}[theorem]{Lemma}

\newtheorem{proposition}[theorem]{Proposition}
\theoremstyle{definition}
\newtheorem{remark}[theorem]{Remark}
\newcommand{\op}{\mathrm{op}}
\newcommand{\vol}{\mathrm{vol}}
\newcommand{\diag}{\mathrm{diag}}
\newcommand{\cc}{\mathrm{cc}}
\newcommand{\tr}{\mathrm{tr}}
\newcommand{\ind}{\mathbf 1}
\newcommand{\F}{\mathbb F}

\newcommand{\softO}{\widetilde O}
\newcommand{\poly}{\operatorname{poly}}

\allowdisplaybreaks[1]
\title{\bfseries\Large Polynomial-Time Decoding of Deterministic Connectivity\\[3pt]
Sketches under Arbitrary Valid Edge Deletions}
\author{Zhihao Yao\\[-1pt]
  {\small New Jersey Institute of Technology}
  \and
  Sichao Liu\\[-1pt]
  {\small Independent Researcher}}

\date{}
\ifdefined\pdfinfoomitdate\pdfinfoomitdate=1\fi
\begin{document}
\maketitle
\begin{abstract}
When links in a network fail, how quickly can we tell which nodes remain connected? Suppose we are given only a sketch of an undirected graph on $n$ vertices and the endpoints of the failed edges. The goal is to recover all connected components, no matter how many edges fail. Khanna, Putterman and Sudan showed that a deterministic sketch of $\softO(n^{7/4})$ bits suffices. Working independently, Parter and Tzalik also achieved this space bound and asked whether one could decode a sketch of $\softO(n^{7/4})$ bits in polynomial time.

We give a deterministic fault-tolerant connectivity oracle that recovers all components exactly in polynomial time. The sketch uses $\softO(n^{7/4})$ bits with unrestricted preprocessing and $n^{7/4+o(1)}$ bits with polynomial preprocessing. To decide which groups of vertices to merge, the decoder tests a short list of cuts obtained by thresholding real-valued functions. We show that when a full pass leaves the groups unchanged, they are exactly the connected components. In~Lean, we prove correctness and both bounds on sketch size for a variant of our algorithm.
\end{abstract}

\section{Introduction}
If a graph is to be queried after a batch of edge failures, how much of it must one remember? We assume that \emph{every failed edge belonged to the original graph}. The decoder can thus subtract failed edges from measurements of the graph. Without that promise, a query deleting all pairs except one would reveal whether that pair was an edge. Distinguishing all graphs would then require quadratic space.

Write $\cc(H)$ for the component partition of a graph $H$, including singletons. An encoder maps a simple undirected graph $G=([n],E)$ to a binary string. The decoder receives only this string and the endpoint pairs of a set $F\subseteq E$ of arbitrary size. It must return $\cc(G-F)$ without access to $G$, graph-specific advice or edge labels.

Khanna, Putterman and Sudan~\cite[Corollary~1.3]{KPS} and, independently, Parter and Tzalik~\cite[Theorem~4.4]{PT} proved that $\softO(n^{7/4})$ bits suffice, where $\softO$ hides polylogarithmic factors. Parter and Tzalik also obtain polynomial preprocessing with $n^{7/4+o(1)}$ bits. The remaining question is how to decode efficiently.

Two vertices are disconnected exactly when a cut with no surviving edge separates them. Parter and Tzalik can test a given cut in polynomial time, but their decoder examines all $2^n$ subsets. They ask whether polynomial decoding is possible at the same space bound~\cite[Section~1]{PT}. We give a polynomial-time decoder for both space regimes.

\begin{theorem}\label{thm:main}
There is a deterministic scheme that encodes $G$ in $n^{7/4+o(1)}$ bits and recovers $\cc(G-F)$ from the encoding and the endpoints of any $F\subseteq E$. Both encoding and decoding take polynomial time.
\end{theorem}

Our decoder starts with blocks of vertices known to be connected. For two vertices in distinct blocks, we ask whether the measurements admit a real-valued relaxation of a cut separating them. If the answer is no, the vertices must be connected, so we merge their blocks. If the answer is yes, the values of a solution give a short list of cuts to inspect. We prove that if a full pass over the pairs produces no merge, the blocks are already the components.

\paragraph{Preprocessing and message length.}
Theorem~\ref{thm:main} uses an explicit family of probes. If we allow unrestricted deterministic preprocessing, we can search for a smaller family and obtain $O(n^{7/4}\log^5(2n))$ bits. This matches the earlier space bound up to polylogarithmic factors~\cite{KPS,PT}. The search depends only on $n$, and the message includes the chosen probes. Section~\ref{sec:message} derives both bounds.

\paragraph{Decoding time and workspace.}
The exponential decoder of Parter and Tzalik uses $\softO(n)$ auxiliary bits~\cite[Theorem~4.4]{PT}. Our decoder stores dense rational matrices. Section~\ref{sec:bits} bounds its temporary storage by $O(n^{12})$ bits, including arithmetic workspace. Both bounds exclude the read-only encoding and query.

Section~\ref{sec:formal} describes the Lean proof and its scope. Two small examples illustrate why the decoder sweeps thresholds and interpolates over erased buckets. Our open-source Lean proofs and scripts for reproducing the experiments are available at \mbox{\url{https://doi.org/10.5281/zenodo.25266474}}~\cite{YL}.

\subsection{Prior work and the computational question}
\paragraph{A known bound on the failures.}
Suppose at most $f$ edges can fail. A sparse certificate in the sense of Nagamochi and Ibaraki~\cite{NI} already gives a simple solution. Take $f+1$ successive spanning forests, removing the edges of each before computing the next. Their union has at most $(f+1)(n-1)$ edges. Every cut either retains all its edges or retains at least $f+1$, since each forest meets the cut if any crossing edge remains. The certificate therefore preserves the component partition after any batch of at most $f$ failures. P\u{a}tra\textcommabelow{s}cu and Thorup~\cite{PT07} showed how to process a batch of $d$ edge updates in $\softO(d)$ time with a representation linear in the size of the graph. Khanna, Konrad and Putterman~\cite[Theorem~1.2]{KKP} give a deterministic approximate distance oracle. As they observe in Section~1.4, testing whether the reported distance is finite gives connectivity with $\softO(n\sqrt f)$ bits.

\paragraph{Randomized sketches and fault labels.}
Ahn, Guha and McGregor~\cite{AGM} used randomized linear measurements to recover a spanning forest in $\softO(n)$ space from a stream of edge insertions and deletions. Duan and Pettie~\cite{DP20} gave a Monte Carlo oracle for edge failures using $\softO(n)$ space. For each fixed failure set the oracle succeeds with high probability. Here a single deterministic message must work for every valid failure set.

A connectivity labeling scheme gives the decoder the labels of the two vertices under consideration and of each failed edge. Dory and Parter~\cite{DP21} gave randomized labels of $O(\log^3 n)$ bits. Long, Pettie and Saranurak obtained deterministic labels of $\softO(\sqrt f)$ bits for up to $f$ edge failures~\cite{LPS25} and later $O(\log^2 n)$ bits for arbitrarily many failures~\cite{LPS26}. In our model the query supplies only the endpoints of the failed edges. Any information needed to reconstruct their labels would have to fit in the encoding.

\paragraph{Deterministic oracles for unrestricted failures.}
The $\widetilde\Omega(n^{3/2})$ lower bounds of~\cite{KPS,PT} already apply to deciding connectivity. A stronger task, finding even one surviving edge whenever one exists, requires $\Omega(n^2)$ bits. To see why, use the observation of Khanna, Putterman and Sudan~\cite[Section~1.1]{KPS}. Store the original edge count in $O(\log n)$ additional bits. Starting with $F=\varnothing$, find one edge, add it to $F$ and repeat until all edges have been found. Every query is valid. The resulting procedure reconstructs the graph, which requires quadratic space.

How can a message determine all the components without revealing an edge? Consider two graphs with the same message and a failure set valid for both. Suppose a cut becomes empty in just one graph. In that graph the original crossing edges are precisely the failed crossing edges. In the other graph the crossing edges form a strict superset.

Khanna, Putterman and Sudan~\cite[Section~4]{KPS} rule out this possibility in two steps. A hierarchy of masks gives common estimates of the crossing counts in the two graphs. Two families of probes force a gap larger than the estimation error whenever one crossing set strictly contains the other. This proves that the message determines the answer. It leaves open how to compute the partition efficiently.

Parter and Tzalik~\cite[Section~4.3]{PT} test a given cut one level at a time. Each level retains at most half the edges of the preceding graph. Suppose no crossing edge survives at the next level. At the current level count the failed crossing edges in two groups, according to whether the mask retains or discards them. The first count minus the second estimates the number of surviving crossing edges. When the estimate is small, a symmetry test distinguishes an empty cut from a nonempty one.

Parter and Tzalik also ask about polynomial decoding with $\softO(nf^{2/5})$ bits for at most $f$ failures~\cite[Section~1]{PT}. We address the unrestricted case. Their faster bounded-failure algorithm uses $\softO(n\sqrt f)$ bits~\cite[Section~6]{PT}.

\subsection{From a cut test to a partition}
We use the matching masks and neighborhood sketches of~\cite{PT}, together with additional finite-field moments. We choose a parameter $t$ that controls how much information we store about each vertex. In particular, the moments let us recover the full neighborhood of a vertex of degree below $t$. The challenge is to decide which vertices to group together when every remaining degree is at least $t$.

\paragraph{Finding reliable blocks.}
The decoder starts at the last level, where the graph is empty, and works back toward the input graph. Suppose we already know the components at the next level. Each lies in a single component at the current level because every edge present at the next level is also present here. Thus we need only consider cuts that keep those known components intact.

For such a cut, take the rectangle of the adjacency matrix with rows on one side and columns on the other. The failures give a signed matrix that approximates this rectangle in operator norm. After removing low-degree vertices, we use that estimate to construct a nonnegative matrix, the \emph{proxy}. A two-step walk on the proxy and a sequence of spectral splits divide the remaining vertices into $r=\softO(n/t)$ cells.

A \emph{component cut} has a union of components on each side. On the remaining vertices we can approximate either side by a union of cells with at most $k=\softO(n^2/t^2)$ errors. The errors can occur at different vertices for different cuts. We solve one polynomial system per bucket of the sketch to locate a single small set containing the errors for every cut. Outside this set, vertices in the same cell agree on all component cuts, so they must be connected. Enforcing these equalities reduces the dimension of the real solution space of the sketch equations to at most $r$.

\paragraph{Using fractional separations.}
For each ordered pair of vertices in different blocks, we seek a potential that assigns a real value to each vertex and takes the values $1$ and $0$ at the pair. If no such potential satisfies our constraints, the two blocks must belong to the same component and we merge them. Finding a potential leaves the question open, since a fractional potential can separate two connected vertices. 

We use the proxy to bound how much each potential varies across edges incident to each vertex. Take the maximum variation at each vertex over all the chosen potentials. Even if a different potential attains the maximum at each vertex, the sum of the squares of these maxima is at most $r$ times a common squared norm bound. Only a small set of vertices can therefore have high variation for any of the potentials. If an edge joins different blocks and neither endpoint belongs to this set, some threshold of the potential for that pair gives a cut on which both endpoints have low crossing degree.

\paragraph{What to recover from a sparse cut.}
On such a cut we need only recover the edges with two light endpoints, that is, endpoints of sufficiently low crossing degree. A vertex of high crossing degree may have too many neighbors for us to identify them all. We detect these vertices, erase the buckets they touch, and decode a bounded-degree binary matrix by parity corrections on a product of two expanders. Polynomial interpolation restores the light edges lost through bucket erasure. If a pass over all pairs produces no merge, every edge between blocks must have an endpoint in the small set of vertices of high variation. This makes the set a vertex cover of the edges between blocks. The linear equations of the empty-cut test then rule out every such edge, even though the decoder never computes the cover.

\subsection{How the method leads to the exponent \texorpdfstring{$7/4$}{7/4}}\label{sec:method}
Why do we need both a potential and a cut test? If we keep only the linear equations of the empty-cut test, we can solve directly for a real potential separating a given pair. On the star in Section~\ref{sec:encode}, however, a fractional solution separates two leaves even though no binary solution does. We must still decide what to do with such a separation. Nor can we expect to recover every crossing edge of a small cut, even when one side is a singleton (Section~\ref{sec:sparse}). We therefore sweep the thresholds of the fractional solution and ask a narrower question. If the \emph{particular pair} under test were an edge, would one of these cuts reveal it?

Fix a potential and count the neighbors of $v$ that a threshold separates from it. The integral of this count over thresholds is the row variation $g_v$. A vertex with small variation rarely has large crossing degree. An additive bound on total cut size directly controls a sum of variations, but we must control a different potential for each tested pair. The signs assigned to the matchings give an operator-norm error bound $h$ of order $\sqrt{n\log n}$. This estimate lets us bound the stronger quantity $\sum_v g_v^2$ by $O(h^2 n)$ for each potential we use. If the potentials belong to a common space of dimension $r$, taking a separate maximum at each vertex increases this bound by at most a factor of $r$ (Lemma~\ref{lem:row}). With the threshold for high variation proportional to $t$, the resulting bound on the number of vertices of high variation is of order
\[
            r\,h^2 n/t^2,\qquad h=O(\sqrt{n\log n}).
\]
If no merge occurs, these vertices cover all the edges between blocks. Linear independence of small sets of probe columns lets us use this bound without identifying the cover.

This calculation also explains why approximation alone is insufficient. We need a low-dimensional space containing the exact component indicators. After peeling, each vertex has at least $t$ neighbors, so the natural target for the dimension is about $n/t$. The walk in Section~\ref{sec:coarse} has normalized trace $O(n/t)$, giving this scale for the number of cells. Spectral splitting controls a squared residual, and hence the \emph{number} of errors for binary indicators. Even a list of at most $k$ errors for one cut would tell us little about the errors for a different union of components. To find a common list, we impose the moment equations for every vector in the $r$-dimensional cell space at once. A polynomial of degree at most $rk$ suffices for each bucket. Thus the same product $rk$ bounds the degree needed to locate errors and, up to logarithmic factors, the size of the final cover.

\paragraph{Choosing the sparsity parameter.}
Increasing $t$ lets us recover more edges, but requires more measurements per vertex. Two constraints determine how small $t$ can be.

First, we count crossing edges in both directions. The error in this count, when estimated from the proxy, can be as large as $hn$ under our bound. Our recovery procedure works on cuts whose count is at most a constant times $t^2$. To use the estimate to select cuts, we need $t^2$ to be at least of order $hn$.

Second, we have enough moments for polynomials of degree $O(t)$. The probe columns are also independent on sets of up to $t$ vertices. Both the degree needed to locate errors and the bound on the cover size are about $rk$.

Ignoring logarithmic factors and the overhead of the probes, these requirements give
\[
  t^2\gtrsim hn,\qquad
  rk\lesssim t,\qquad
  r\asymp n/t,\qquad k\asymp h^2 n/t^2 .
\]
The second constraint gives
\[
 rk\asymp \frac{n}{t}\,\frac{h^2 n}{t^2}
       =\frac{h^2 n^2}{t^3}\lesssim t
 \quad\Longrightarrow\quad t^4\gtrsim h^2 n^2 .
\]
This is precisely the square of the first constraint. Since $h$ is of order $\sqrt n$ up to logarithmic factors, both constraints lead to $t^4\gtrsim n^3$. We therefore take
\[
 t\approx n^{3/4},\qquad nt\approx n^{7/4}.
\]
The factor of $n$ in the space bound comes from storing about $t$ measurements per vertex. Section~\ref{sec:params} determines the extra factors needed to construct the probes, and Section~\ref{sec:message} counts the bits.

The savings are asymptotic. With our constants, the construction that searches for probes uses a full adjacency matrix until $\log_2(2n)>4.096\cdot 10^{27}$. Section~\ref{sec:searched} derives this cutoff.

\section{Parameters and probes}\label{sec:params}
We use the Euclidean operator norm. For a symmetric nonnegative matrix $L$, define the \emph{directed cut mass} of a set $S$ of its indices by
\[
  \sum_{v,w}L_{vw}|\ind_S(v)-\ind_S(w)|.
\]
For an adjacency matrix this counts each crossing edge twice. In the spectral splitting argument, the weight of a split counts each crossing pair once.

For $n<2$ the singleton partition gives the answer. Assume $n\ge2$. Write $q=\lceil\log_2(2n)\rceil$, $h_0=4\lceil\sqrt{nq}\rceil$ and $h=2h_0+2$. The two constructions use the same decoder and the following constants.
\begin{center}\small
\begin{tabular}{@{}ccl@{}}
\toprule
Parameter & Value & Role in the decoder \\
\midrule
$\epsilon$ & $10^{-5}$ & Fraction of incidences that expansion may lose \\
$\gamma$ & $10^{-2}$ & Fraction of shared buckets that triggers inclusion in $H^+$ \\
$a$ & $10^{-5}$ & Every vertex of crossing degree at least $at$ is marked \\
$c$ & $10^{-10}$ & Sparse recovery applies up to directed cut mass $ct^2$ \\
\bottomrule
\end{tabular}
\end{center}
The parameter $t$ controls the size of the sketches at each vertex. We specify it separately for each family of probes. Set
\[
 r_0=\lceil 100 q n/t\rceil,\qquad
 k=\left\lceil 10^{16} h^2 n q^5/t^2\right\rceil .
\]
Here $r_0$ bounds the number of coarse cells and $k$ the errors per cut. We use the following notation throughout the decoder.

\begin{center}\small
\begin{tabular}{@{}lp{.68\linewidth}@{}}
\toprule
Symbol & Meaning \\
\midrule
$G_i,F_i,M_i$ & Graph, failed edges and mask at level $i$ \\
$W,A,A'$ & Remaining vertices after peeling and the two adjacency matrices on $W$ at levels $i$ and $i+1$ after failures \\
$J,Y,Y'$ & Signed matrix computed from failures and the two proxies \\
$B,R,\ell,\chi_j$ & Bucket matrix, number of buckets, buckets per vertex and indicator of bucket $j$ \\
$V,p$ & Moment matrix and prime modulus \\
$Q,P,Z$ & Partition into cells, a cell or part being split, and the common set of possible errors \\
$\mathcal P$ & Current partition of all $n$ vertices into blocks \\
$C,H,H^+$ & Signed crossing matrix, marked vertices and enlarged set used for bucket removal \\
$U_*,\overline U$ & Cover of edges between blocks and its enlargement \\
\bottomrule
\end{tabular}
\end{center}

Let $B\in\{0,1\}^{R\times n}$ have $\ell$ ones per column. Columns represent vertices and rows represent \emph{buckets}. A vertex $v$ belongs to bucket $j$ if $B_{jv}=1$. Write $\Gamma(U)$ for the set of buckets containing at least one vertex of $U$, and abbreviate $\Gamma(\{v\})$ to $\Gamma(v)$. We need the lossless expansion property
\begin{equation}\label{eq:lossless}
 |\Gamma(U)|\ge (1-\epsilon)\ell |U|\qquad (|U|\le 2t).
\end{equation}
We write $\chi_j$ for the transpose of row $j$ of $B$. Every nonempty set of at most $2t$ columns meets some bucket exactly once. Otherwise the columns would meet at most half as many buckets as they have incidences, contrary to expansion. These columns are linearly independent over every field. Indeed, a nonzero dependence would have a bucket meeting its support in just one column.

Write $V$ for the $(4t+1)\times n$ Vandermonde matrix $V_{iv}=v^i$ over $\F_p$, with $0\le i\le4t$ and $2n<p<4n$ prime. We use original vertex labels as field elements, also on induced subgraphs. The required size conditions, in addition to $R\le n$, are
\begin{align}
2t&\le n,\quad t\ge10^{10},\quad 9hn\le ct^2,\quad k(r_0+1)\le t,\nonumber\\
2Rr_0 k/(\ell t)&\le t/10,\qquad
 36 r_0 h^2 n/(at/100)^2\le t/10. \label{sizes}
\end{align}
If any check fails, the encoder uses a tag and a full adjacency matrix instead. In this case the decoder deletes the listed edges and runs graph search. We show that the fallback affects only finitely many values of $n$. All ceiling operations on fractional powers or logarithms in the construction are computable by integer comparisons.

\subsection{Explicit probes for polynomial preprocessing}\label{sec:explicit}
We first construct the probes for a given $t$ and bound their number. This will tell us how much to increase $t$ beyond the estimate $n^{3/4}$ in Section~\ref{sec:method}. Set
\[
 \beta_0=2^{\lceil\sqrt q\rceil},
 \qquad \ell=2^{\lceil\log_2(\beta_0q^2/\epsilon)\rceil}.
\]
Choose the least integers $d,j$ with $\ell^d\ge n$ and ${\beta_0}^j\ge 2t$, respectively, and put $R=\ell^{j+1}$. Label the $n$ columns by distinct polynomials $f$ of degree less than $d$ over $\F_\ell$, and choose an irreducible polynomial $E$ of degree $d$. For $0\le i<j$ put $f_i=f^{{\beta_0}^i}\bmod E$. The buckets containing column $f$ are the tuples
\[
 (y,f_0(y),\ldots,f_{j-1}(y))\in\F_\ell^{j+1},\qquad y\in\F_\ell .
\]
The first coordinate makes the $\ell$ neighbors distinct. The next lemma is the lossless expansion guarantee of Guruswami, Umans and Vadhan~\cite[Theorem~3.3]{GUV} specialized to our parameters. We include its counting argument to track the size of the probe family.

\begin{lemma}\label{lem:guv}
Under the size checks this construction satisfies \eqref{eq:lossless}.
\end{lemma}
\begin{proof}
Let $\nu =\ell-(d-1)(\beta_0-1)j\ge(1-\epsilon)\ell$, using $d,j\le q$. If $s\le 2t$ columns had fewer than $\nu s$ neighbors, there would be a nonzero polynomial
\[
 Q(Y,Z_0,\ldots,Z_{j-1})=
 \sum_{i=0}^{s-1}Q_i(Y)\prod_{a'=0}^{j-1}Z_{a'}^{i_{a'}},\qquad
 \deg Q_i<\nu ,
\]
vanishing on all these neighbors. Indeed, the $\nu s$ free coefficients satisfy fewer than $\nu s$ homogeneous linear constraints. Here $(i_0,\ldots,i_{j-1})$ are the base-$\beta_0$ digits of $i$, least significant first. For each selected $f$, substituting $Z_{a'}=f_{a'}(Y)$ gives a univariate polynomial of degree below $\ell$ with $\ell$ roots. Thus $Q(Y,f_0(Y),\ldots,f_{j-1}(Y))$ vanishes identically.

Divide all $Q_i$ by their largest common power of $E$. We can cancel this factor from each polynomial identity before reducing modulo $E$. At least one coefficient is now nonzero modulo $E$. Over the field $\F_\ell[Y]/(E)$, substitute $Z_{a'}=Z^{{\beta_0}^{a'}}$. The base-$\beta_0$ representation makes the monomial indexed by $i$ equal to $Z^i$, so the resulting polynomial is nonzero and has degree less than $s$. Each of the $s$ distinct selected $f$ is a root, since $f_{a'}=f^{{\beta_0}^{a'}}$ in this field. This contradicts the degree bound.
\end{proof}

\paragraph{Choosing $t$ for the explicit probes.}
The number of buckets affects the size of the set of possible errors in Lemma~\ref{lem:locate}. The corresponding condition in~\eqref{sizes} can be written as
\[
 20\,\frac{R}{\ell t}\,\frac{r_0 k}{t}\le 1.
\]
We bound the two ratios separately. By minimality of $j$, we have ${\beta_0}^j<2\beta_0t$. When $2t\le n$, we also have $j=O(\sqrt q)$. Since $\ell/\beta_0\le 2q^2/\epsilon$,
\[
 \frac{R}{\ell t}=\frac{\ell^j}{t}
 < 2\beta_0(\ell/\beta_0)^j\le 2^{O(\sqrt q\log q)} .
\]
For $t=n^{3/4+o(1)}$, both $n/t$ and $h^2n/t^2$ grow polynomially, so the ceilings in $r_0$ and $k$ change the estimates by at most constant factors. Substituting $h^2=O(nq)$ gives
\[
 r_0 k/t=O(q^7 n^3/t^4),\qquad
 r_0 h^2 n/t^3=O(q^2 n^3/t^4).
\]
Writing $t$ as $n^{3/4}$ times a factor $L$, we have $n^3/t^4=L^{-4}$. Thus it suffices for $L^4$ to dominate $q^7 2^{O(\sqrt q\log q)}$. We also want $L=n^{o(1)}$. The exponent $2/3$ is a convenient choice because
\[
 \sqrt q\log q=o(q^{2/3})\qquad\text{and}\qquad q^{2/3}=o(q).
\]
We therefore take
\[
 t=\lceil n^{3/4}\rceil\,2^{\lceil q^{2/3}\rceil}.
\]
Now $n^3/t^4\le 2^{-4q^{2/3}}$, so the bounds on $r_0 k/t$ and $r_0 h^2 n/t^3$ tend to zero, even after multiplication by $R/(\ell t)$. Also $hn/t^2=O(\sqrt q\,2^{-2q^{2/3}})$ and $\ell\le 2^{O(\sqrt q)}$, whence $R=n^{3/4+o(1)}$. This verifies all the size conditions for sufficiently large $n$.

\subsection{Logarithmic degree with unrestricted preprocessing}\label{sec:searched}
An exhaustive search lets us make $R/(\ell t)$ a constant. The estimate for $r_0 k/t$ in Section~\ref{sec:explicit} then requires only that $L^4$ dominate $q^7$. Taking $L=q^2$ gives $r_0 k/t=O(1/q)$. More precisely, use $t=\lceil n^{3/4}\rceil q^2$, $\ell=\lceil 3q/\epsilon\rceil$, $\lambda =\lceil32/\epsilon\rceil$ and $R=\lambda t\ell$. A layer consists of one hash from $[n]$ into $\lambda t$ buckets. Use disjoint buckets across layers. We claim that $\ell$ suitably chosen layers give \eqref{eq:lossless}.

Sample the hashes independently and uniformly. For a fixed set of size $1\le s\le 2t$, expose its images in each layer in order. The conditional probability of collision with a previous image in that layer is at most $2/\lambda $. Each collision reduces the number of distinct buckets by one. A violation of~\eqref{eq:lossless} therefore requires at least $m=\lceil\epsilon\ell s\rceil$ collisions, with probability at most
\[
 \binom{\ell s}{m}(2/\lambda )^m\le (2e/(\lambda \epsilon))^m\le 4^{-3qs}.
\]
There are at most $n^s$ sets of size $s$, so the probability of any violation is at most $\sum_{s\ge1}(n4^{-3q})^s<1$. Enumerate the layer families deterministically and check all required sets until one succeeds. The resulting $B$ is stored in the encoding. Only preprocessing uses this exhaustive search.

\paragraph{When do the searched probes apply?}
For the constants above, all the size checks pass if and only if
\[
 \log_2(2n)>q_*,\qquad q_* = 20\lambda \cdot100\cdot64\cdot10^{16}
     = 4.096\cdot10^{27}.
\]
The cutoff comes from the bound on the number of exceptional vertices in Lemma~\ref{lem:locate}. Since $R=\lambda t\ell$, the corresponding inequality in~\eqref{sizes} is $\rho:=20\lambda  r_0 k/t\le1$. Write $x=n^{1/4}$ and $t_0=x^3q^2$. Ignoring the ceilings in $r_0$ and $k$ gives the lower bound
\[
 \rho\ \ge\ \frac{q_*}{q}
       \left(\frac{h}{8x^2\sqrt q}\right)^2
       \left(\frac{t_0}{t}\right)^4 .
\]
If $R>n$, one size check has already failed. Assume $R\le n$. Since $t\ge x^3q^2$, we have $x\ge \lambda \ell q^2=9.6\cdot10^{11}q^3$. Thus
\[
 \frac{h}{8x^2\sqrt q}\ \ge\ 1+\frac{1}{4x^2\sqrt q}
    \ >\ (1+x^{-3})^2\ \ge\ (t/t_0)^2 .
\]
Consequently $\rho>q_*/q$. Thus for every $q\le q_*$ at least one of the checks $R\le n$ and $\rho\le1$ fails.

Conversely, suppose $q>q_*$. Then $x>2^{(q-2)/4}>q^6$ and $t_0\le t\le2t_0$. Put $u=q^{-2}$. Using $\lceil y\rceil\le y+1$ in the definitions gives
\[
 h\le8x^2\sqrt q(1+u),\qquad
 r_0\le\frac{100x}{q}(1+u),\qquad
 k\le64\cdot10^{16}x^2q^2(1+u)^3 .
\]
In the last bound two factors of $1+u$ come from squaring the bound on $h$, and the third absorbs the ceiling. Hence
\[
 \rho\le\frac{q_*}{q}(1+u)^4
 \le\frac{q_*}{q}(1+15/q^2)<1,
\]
where the last inequality uses $q\ge q_*+1$. Also $2t\le R\le 2\lambda \ell x^3 q^2\le n$ and $t\ge10^{10}$. Since $h\le 9x^2\sqrt q$, we have $9hn/t^2\le81/q^{7/2}<c$. The moment bound follows from $k(r_0+1)\le2r_0 k\le t$. For the last inequality of~\eqref{sizes}, the definition of $k$ gives
\[
 \frac{360 r_0 h^2 n}{(a/100)^2 t^3}
 \le \frac{3.6}{q^5}\,\frac{r_0 k}{t}<1 .
\]
This verifies all the size checks when $q>q_*$. Since $q_*$ is an integer, $q>q_*$ is equivalent to the stated strict inequality. The cutoff depends on the constants in this construction.

\section{Encoding and accessible information}\label{sec:encode}
Write $A_X$ for the adjacency matrix of a graph or edge set $X$. We first describe the mask hierarchy, then the exact measurements, and finally a matrix used to guide the search.

\subsection{Signing matchings}
Before the failure set $F$ is known, the encoder builds a hierarchy of graphs $G_i$ on the same vertex set $[n]$. Level zero is the original input graph, $G_0=G$. To pass from a nonempty level $i$ to the next, the encoder computes a \emph{mask} $M_i\subseteq\binom{[n]}{2}$ from $G_i$. The mask specifies which unordered vertex pairs to keep. Thus $E(G_{i+1})=E(G_i)\cap M_i$. We require both
\[
 |E(G_{i+1})|\le \tfrac12|E(G_i)|\qquad\text{and}\qquad \|A_{G_i}-2 A_{G_{i+1}}\|_{\op}\le h_0 .
\]
The edge count alone does not imply the operator bound. For even $n$, let $G_i=K_n$ and split its vertices into two equal halves. Keep just the edges within each half. Fewer than half the edges remain. Let $s\in\{+1,-1\}^n$ be the column vector with $s_v=+1$ on the first half and $s_v=-1$ on the second. The outer product $s\,s^\top$ has entry $s_us_v$ at $(u,v)$. For distinct vertices this entry is $+1$ within a half and $-1$ across the halves. The signed difference has the opposite signs off the diagonal and zeros on the diagonal, so
\[
 A_{G_i}-2A_{G_{i+1}}=I-s\,s^\top .
\]
Since $s^\top s=n$, the eigenvalue in the direction of $s$ is $1-n$. The other eigenvalues are $1$, so the operator norm is $n-1$.

The first even $n$ for which this exceeds $h_0$ is $150$. For $q\le8$ we have $n\le2^{q-1}\le16q$. For $q=9$ the inequality $n\le16q$ continues to hold through $n=144$. Throughout this range $4\sqrt{nq}\ge n$. At $n=146,148,150$ we have $q=9$ and $h_0=4\lceil 3\sqrt n\rceil=148$. Only the last of these three orders gives $n-1>h_0$.

Following Parter and Tzalik~\cite[Lemma~4.6 and Appendix~B]{PT}, we fix a partition of all unordered vertex pairs into at most $n$ matchings. The partition is the same at every level. At each level $i$ we assign signs to the matchings afresh using the edges of $G_i$. We retain the sign class with fewer edges of $G_i$ (the negative class in a tie). The union of its matchings is $M_i$. Lemma~\ref{lem:mask} implements their matching construction with a direct trace calculation. We give the calculation to specify the constant in $h_0$ and the arithmetic used in preprocessing.

\begin{lemma}\label{lem:mask}
A mask as above has an $n$-bit description and can be found deterministically in polynomial time.
\end{lemma}
\begin{proof}
Form the matchings by a fixed round-robin schedule, rotating all but one vertex between rounds. For odd $n$, add a dummy vertex and omit its incident pairs. At level $i$, start with $S=0$ and process the matchings in order. For a matching $H$, let $T_H$ be the adjacency matrix of $H\cap E(G_i)$. Choose $\sigma\in\{+1,-1\}$ to minimize $\tr((S+\sigma T_H)^{2q})$, taking $+1$ in a tie. Assign $\sigma$ to all of $H$ and update $S\gets S+\sigma T_H$.

Each $T_H$ has operator norm at most one. Just before an update write $z=(\tr(S^{2q})/n)^{1/q}$. Expand $(S+\sigma T_H)^{2q}$ into products of $2q$ factors in their original order. Averaging over the two signs cancels every product with an odd number of factors $T_H$. For a product with $2j$ factors $T_H$, the normalized Schatten H\"older inequality with exponent $2q$ for every factor bounds the absolute trace divided by $n$ by $z^{q-j}$. Since we choose the sign with smaller trace, the new normalized trace is at most
\[
 \sum_{j=0}^q \binom{2q}{2j}z^{q-j}\le (z+2q)^q ,
\]
since $\binom{2q}{2j}/\binom qj=\prod_{i=1}^j(2q-2i+1)/(2i-1)\le(2q)^j$. Thus each update increases $z$ by at most $2q$. At the end $\|S\|_{\op}\le n^{1/(2q)}\sqrt{2qn}\le h_0$.

If more than half of the edges of $G_i$ have negative sign, reverse all signs. This replaces $S$ by $-S$ without changing its norm. Taking $M_i$ to be the union of the negative matchings now gives $S=A_{G_i}-2A_{G_{i+1}}$ and retains at most half the edges. One bit per matching records the final sign, so each mask uses at most $n$ bits. The trace comparisons use integers of $O(q^2)$ bits.
\end{proof}

\subsection{The message and the induction}\label{sec:message}
The encoder stores the tag, $n$, the prime $p$, the parameters $t,R,\ell$, the sparse columns of $B$ and the number of nonempty levels. For each nonempty level $i$, store the bits of $M_i$ and the two products
\[
 BA_{G_i}\ \text{over the integers},\qquad VA_{G_i}\ \text{over }\F_p .
\]
\paragraph{Counting bits.}
There are at most $2q$ nonempty levels, since each mask retains at most half the edges. The empty terminal level is implicit. At each nonempty level the two products have $n(R+4t+1)$ entries altogether. An integer entry is at most $n$ and a field element is represented by an integer below $p<4n$, so $O(q)$ bits per entry suffice. The mask costs at most $n$ bits per level. Listing the $\ell$ bucket indices in each column of $B$ costs $O(n\ell q)$ bits once for the entire hierarchy. Including the parameters, the message uses
\[
 O\bigl(n(R+t)q^2+n\ell q\bigr)\ \text{bits}.
\]
For the explicit probes, Section~\ref{sec:explicit} gives $R/t\le 2^{O(\sqrt q\log q)}$. Substituting the chosen $t$ and absorbing the powers of $q$ gives the bound in Theorem~\ref{thm:main},
\[
 n^{7/4}\cdot 2^{O(q^{2/3})}
 = n^{7/4}\cdot 2^{O((\log(2n))^{2/3})}
 = n^{7/4+o(1)}\ \text{bits}.
\]
For the probes found by search, $\ell=O(q)$ and $R=O(tq)$. Using $t=\lceil n^{3/4}\rceil q^2$ gives
\[
 O(ntq^3)=O(n^{7/4}q^5)=O(n^{7/4}\log^5(2n))\ \text{bits}.
\]
In both cases the adjacency-matrix fallback affects only finitely many input sizes.

\paragraph{Decoding one level at a time.}

The decoder sets $F_0=F$ and $F_{i+1}=F_i\cap M_i$. To test whether a pair belongs to $M_i$, it reads the bit for the unique matching containing that pair. The promise $F\subseteq E(G)$ and the definition of $G_{i+1}$ imply by induction that $F_i=F\cap E(G_i)$. The decoder therefore obtains $BA_{G_i-F_i}$ and $VA_{G_i-F_i}$ by subtracting $BA_{F_i}$ and $VA_{F_i}$ from the stored products.

The last level has no edges, so its components are singletons. The decoder works back one level at a time. At level $i$, we call the components of $G_{i+1}-F_{i+1}$ the \emph{child blocks}. We initialize the partition of all $n$ vertices with these blocks. Since $G_{i+1}-F_{i+1}$ is a subgraph of $G_i-F_i$, each block lies in a single component of $G_i-F_i$. We will maintain this property through every merge.

\begin{lemma}[Moment recovery]\label{lem:mom}
Given the first $2s$ moments, starting at power zero, of a vector over $\F_p$ indexed by the known vertex labels, there is a polynomial-time procedure recovering the vector whenever it has at most $s$ nonzeros. On inputs with larger support it may return an arbitrary vector.
\end{lemma}
\begin{proof}
Write the moments as $\mu_i=\sum_v x_v v^i$. Solve for a monic polynomial $\Lambda(X)=\sum_{j=0}^s c_jX^j$ with
$\sum_{j=0}^s c_j\mu_{i+j}=0$ for $0\le i<s$.
If $x$ has at most $s$ nonzeros, take the product of $X-v$ over its support and multiply by a power of $X$ to reach degree $s$. This gives one feasible polynomial. Every solution satisfies $\sum_v x_v\Lambda(v)v^i=0$ for $0\le i<s$. The vector with entries $x_v\Lambda(v)$ is supported on at most $s$ labels. The corresponding Vandermonde columns are linearly independent, so $x_v\Lambda(v)=0$ for every $v$. Thus every label in the support is a root of $\Lambda$. Test all known labels for roots, solve for the weights on the roots and verify the moments. Return zero if any step fails. A vector with larger support can have the same moments as a sparse vector, so we never use successful reconstruction as a certificate of sparsity.
\end{proof}

\paragraph{Peeling.} Each column sum of the integer sketch is $\ell$ times the corresponding degree, since each vertex belongs to $\ell$ buckets. Whenever a vertex has current degree below $t$, the decoder recovers its neighbors from its moment column by Lemma~\ref{lem:mom}. It merges the vertex's block with the blocks of these neighbors, subtracts the incident edges from both sketches and removes the vertex from the graph used for peeling. The partition still includes all $n$ vertices. In particular, it records connections through vertices already removed.

Let $W$ be the set of vertices left after peeling. If $W$ is empty, every edge of $G_i-F_i$ was processed when its first endpoint was removed, so the partition is complete. Otherwise, define the two adjacency matrices on the remaining vertices by
\[
 A=A_{G_i-F_i}[W,W],\qquad A'=A_{G_{i+1}-F_{i+1}}[W,W].
\]
We call $W$ the \emph{core}. Its minimum degree in $A$ is at least $t$. For the rest of this level we restrict $B,V$ to the columns indexed by $W$. The decoder knows $BA$ and $VA$. It does not have either adjacency matrix.

A \emph{true cut} on $W$ is the restriction to $W$ of a union of components of $G_i-F_i$. In particular, a true cut cannot separate two core vertices joined by a path through peeled vertices.

\subsection{Exact identities and a limitation}
Put $M_A(x)=\diag(x)A-A\diag(x)$. For $U,L$ chosen from $B,V$ the decoder can form
\[
 U M_A(x)L^\top=U\diag(x)(LA)^\top-(UA)\diag(x)L^\top .
\]
Use $\F_p$ for a combination involving $V$, reducing integer entries as needed. For $B,B$ one can also work over the rationals or reduce modulo two. In particular
\begin{equation}
 \mathcal C(x)=B M_A(x)B^\top=0 \label{skew}
\end{equation}
is a known system of homogeneous linear equations. Every true cut indicator $x$ satisfies it. Indeed, $(M_A(x))_{uv}=(x_u-x_v)A_{uv}=0$, since $x$ agrees at the endpoints of every edge of $A$. These equations are the skew parts of the symmetry tests of~\cite[Section~4.1]{PT}.

\begin{remark}[The kernel can separate connected vertices]
Consider~\eqref{skew} before peeling on a star with center $\omega$ and $R<n-1$. The $n-1$ leaf columns of $B$ are dependent. Choose a nonzero real vector $z$ with $Bz=0$ and $z_\omega=0$. Since every column sum is $\ell>0$, the entries of $z$ sum to zero and include both signs. Writing $e_\omega$ for the unit vector at the center, we have
\[
 M_A(z)=z e_\omega^\top-e_\omega z^\top .
\]
Multiplying by $B$ on the left and $B^\top$ on the right gives $\mathcal C(z)=0$. A constant shift leaves all differences unchanged, so we can rescale and translate $z$ to have minimum $0$ and maximum $1$. Two connected leaves now attain these values.

In contrast, suppose a binary vector $x$ assigns a leaf a different value from the center. By expansion on this pair, some bucket $j$ contains the leaf and omits $\omega$. The vector $M_A(x)\chi_j$ is supported at the center, where its entry is the sum of $x_\omega-x_v$ over the leaves $v$ in bucket $j$. The nonzero summands have the same sign, and there is at least one. Since column $\omega$ of $B$ is nonzero, $BM_A(x)\chi_j\ne0$. Thus every binary solution of~\eqref{skew} is constant. The star is easy to peel, but it illustrates why a real solution separating two vertices does not certify disconnection.
\end{remark}

\subsection{A nonnegative proxy for the core}\label{sec:proxy}
The decoder can form the signed matrix $J=(2A_{F_{i+1}}-A_{F_i})[W,W]$ from the query and the masks. Subtracting the failed edges at both levels gives
\[
 A-2A'-J=(A_{G_i}-2A_{G_{i+1}})[W,W].
\]
Lemma~\ref{lem:mask} bounds the operator norm of the right side by $h_0$. The decoder knows $J$, the degrees in $A$ and the child partition. From this information it constructs two symmetric matrices $Y,Y'$ on $W$. Both have entries in $[0,1]$ and zero diagonal. We require $Y'$ to vanish between distinct child blocks and impose
\[
 \|Y-2Y'-J\|_{\op}\le h_0+1,\qquad
 \left|\sum_w Y_{vw}-\deg_A(v)\right|\le1 .
\]
The unknown pair $A,A'$ satisfies these constraints, with spectral error at most $h_0$ and degree error zero. Section~\ref{cost} shows how to compute a rational pair with the stated slack. Each row sum $d_v=\sum_w Y_{vw}$ is at least $t-1\ge t/2$.

What does the proxy tell us about a cut? We say that $S\subseteq W$ \emph{respects the child blocks} if no child block meets both $S$ and $W\setminus S$. For every such $S$,
\begin{equation}\label{proxy}
 \|(Y-A)[S,W\setminus S]\|_{\op}\le h .
\end{equation}
To see this, restrict $A-2A'-J$ and $Y-2Y'-J$ to the rectangle $S\times(W\setminus S)$. Both $A'$ and $Y'$ vanish there. Restriction cannot increase the operator norm, so the triangle inequality gives the bound $h_0+(h_0+1)\le h$. For a true cut, $A$ also vanishes on the rectangle, giving the same bound on $Y$ there.

\paragraph{From cuts to potentials.}
For a symmetric nonnegative matrix $L$ and a real vector $x$, define the variation at vertex $v$ by
\[
 g_v^L(x)=\sum_w L_{vw}|x_v-x_w|.
\]
For a binary vector, this is the total weight of the edges from $v$ to the opposite side of the cut. We can recover the variation for a real vector by adding up the contributions of its threshold cuts.

Suppose $x$ is constant on each child block in $W$. Then each threshold set $S_s=\{v\in W:x_v>s\}$ respects the child blocks. Let $\Delta_s$ agree with $A-Y$ across this cut and vanish elsewhere. Its two crossing rectangles are transposes of each other. Squaring $\Delta_s$ gives a block diagonal matrix, so $\|\Delta_s\|_{\op}$ is the norm of either crossing rectangle and is at most $h$ by~\eqref{proxy}.

At vertex $v$, the entry of $\Delta_s\mathbf 1$ is the difference between the two crossing degrees. Each pair $v,w$ contributes to this difference for an interval of thresholds of length $|x_v-x_w|$. Thus
\[
 g^A(x)-g^Y(x)=\int_{\min x}^{\max x}\Delta_s\mathbf 1\,ds.
\]
The integrand has Euclidean norm at most $h\sqrt n$, giving
\begin{equation}\label{coarea}
 \|g^A(x)-g^Y(x)\|_2\le h\sqrt n\,(\max x-\min x).
\end{equation}
For the indicator of a cut respecting child blocks, summing the entries of $g^A(x)-g^Y(x)$ gives the difference in directed cut mass. By Cauchy--Schwarz this difference is at most $hn$ in absolute value.
The bound concerns the whole cut. A single positive entry of $Y$ cannot certify that its two vertices are connected.

\section{A low-dimensional space containing every true cut}\label{sec:coarse}
We first find a partition such that each true cut is close to a union of its cells. The vertices where the two indicators differ may depend on the cut. We then use the moments to find one small set containing all these errors. Outside that set, vertices in the same cell agree on every component indicator and can therefore be merged.

\subsection{A walk through columns of sufficient mass}
\begin{lemma}[Coarse cells]\label{lem:coarse}
From $Y$ alone one can deterministically find a partition $Q$ of $W$ into at most $r_0$ cells such that every true cut indicator differs in at most $k$ positions from a binary vector constant on the cells. The exceptional positions may initially depend on the cut.
\end{lemma}
\begin{proof}
Give every vertex weight $d_v$ and write $\vol(U)=\sum_{v\in U}d_v$. Start with $U=W$ and repeat until $U$ is empty. Even as $U$ shrinks, we continue to use all the columns of the original core $W$. In each round form column masses $\mu_j=\sum_{v\in U}Y_{vj}$ for $j\in W$ and the symmetric matrix on $U$
\[
 K_{vw}=\sum_{j:\ \mu_j\ge t|U|/(8n)}Y_{vj}Y_{wj}/\mu_j .
\]
To interpret $K$, start at $v$ and choose column $j$ with probability $Y_{vj}/d_v$. If the column is below the threshold, stop. Otherwise choose $w\in U$ with probability $Y_{wj}/\mu_j$. The probability of reaching $w$ is $K_{vw}/d_v$.

Each retained column contributes a nonnegative rank-one matrix of total mass $\mu_j$. Thus $K$ is positive semidefinite and its row sum at $v$ is the sum of $Y_{vj}$ over the retained columns, at most $d_v$. Before discarding columns, the sum of the column masses is $\vol(U)$. Discarding columns below the threshold removes at most $n\cdot t|U|/(8n)\le\vol(U)/4$, so at least $3\vol(U)/4$ remains.
For $P\subseteq U$ we write $K(P,P)=\sum_{v,w\in P}K_{vw}$ and let $L_P$ be the Laplacian of $K[P,P]$. It uses only weights internal to $P$, and diagonal loops cancel.

\paragraph{Transferring the cut bound.}
Fix a true cut indicator $x$ and put
\[
 \beta_v=\sum_{j\in W}Y_{vj}|x_v-x_j|,\qquad e_j=\sum_{w\in U}Y_{wj}|x_w-x_j|.
\]
Let $S$ be the side where $x=1$. The entries of $e$ on $W\setminus S$ are obtained by applying $Y[W\setminus S,S]$ to the indicator of $U\cap S$ on $S$. Since $A$ vanishes there, \eqref{proxy} bounds the squared norm of these entries by $h^2|U\cap S|$. Interchanging the two sides bounds the other squared norm by $h^2|U\setminus S|$. Thus $\sum_j e_j^2\le h^2|U|$. The same argument with $W$ in place of $U$ gives $\sum_v\beta_v^2\le h^2 n$.
Write $L_K=L_U$. In the expression for $(L_Kx)_v$, bound $|x_v-x_w|$ by $|x_v-x_j|+|x_j-x_w|$ for each retained column $j$. This gives
\[
 |(L_K x)_v|\le \beta_v+\sum_{j\ {\rm kept}}Y_{vj}e_j/\mu_j .
\]
Weighted Cauchy--Schwarz now yields
\[
 \sum_{v\in U}\frac{(L_Kx)_v^2}{d_v}
 \le 2\sum_v \beta_v^2/d_v+2\sum_{j\ {\rm kept}}e_j^2/\mu_j
 \le 20h^2 n/t .
\]
Indeed, $\sum_{j\ {\rm kept}}Y_{vj}\le d_v$, so the squared second term in the coordinate bound divided by $d_v$ is at most $\sum_{j\ {\rm kept}}Y_{vj}(e_j/\mu_j)^2$. Summing over $v\in U$ cancels one factor of $\mu_j$ in the denominator. The last inequality uses $d_v\ge t/2$ and $\mu_j\ge t|U|/(8n)$ for every retained column.
\paragraph{Spectral splitting.}
Recursively split $U$ using $K$ and the \emph{original} weights $d$. For a part $P$, let $d_P$ be the column vector of weights on $P$, and put $D_P=\diag(d_P)$ and $D=D_U$. We stop splitting $P$ when the following inequality holds in the positive semidefinite order.
\[
 L_P\succeq\eta (D_P-d_Pd_P^\top/\vol(P)),\qquad
 \phi=1/(100q),\quad\eta=\phi^2/8 .
\]
A singleton satisfies the inequality. If a part $P$ violates it, symmetric elimination gives a vector $y$ witnessing the violation. Let $m$ be a weighted median of $y$ with weights $d_v$. Consider the two nonnegative vectors $(y-m)_+$ and $(m-y)_+$, taking positive parts coordinatewise. Each support has volume at most $\vol(P)/2$. For each pair of vertices, the sum of the squared differences for these two vectors is at most $(y_v-y_w)^2$. Their energies therefore sum to at most $y^\top L_Py$. Their squared $D_P$-norms sum to $\sum_{v\in P}d_v(y_v-m)^2$, at least the weighted variance about the mean. Since $y$ violates the displayed inequality, one of the two vectors, say $f$, is nonzero and satisfies $f^\top L_P f<\eta f^\top D_P f$.

For $s\ge0$, let $S_s=\{v\in P:f_v^2>s\}$. This is always a side of smaller or equal volume. Integrating its volume over $s$ gives $f^\top D_P f$. The integral of the crossing weights is
\[
 \sum_{\substack{v<w\\v,w\in P}}K_{vw}|f_v^2-f_w^2|
 \le \sqrt{2(f^\top L_P f)(f^\top D_P f)}
\]
by Cauchy--Schwarz applied to $|f_v-f_w|(f_v+f_w)$ and the row sum bound. Comparing the integrals shows that some nonempty $S_s$ has crossing weight at most $\sqrt{2\eta}\,\vol(S_s)$. We find such a split by checking the finitely many threshold sets.

\paragraph{Progress and number of cells.}
Since $\sqrt{2\eta}\le\phi$, each split has crossing weight at most $\phi$ times the smaller volume. Whenever a vertex lies on the smaller side, the volume of its part drops by at least a factor of two. Since the initial volume is at most $n^2$ and every vertex has weight at least one, a vertex can lie on the smaller side at most $2q+1$ times. Counting both directions of each crossing pair, we lose at most $2\phi(2q+1)\vol(U)\le\vol(U)/12$ in directed mass. Thus the terminal parts have total internal mass at least $(3/4-1/12)\vol(U)=2\vol(U)/3$.

Retain as cells the terminal parts $P$ with $K(P,P)\ge\vol(P)/2$. Let $V_{\rm ret}$ be their total volume. Each retained part has internal mass at most its volume, and each other part has internal mass below half its volume. Consequently
\[
 2\vol(U)/3\le V_{\rm ret}+\tfrac12(\vol(U)-V_{\rm ret}),
 \qquad\text{so}\qquad V_{\rm ret}\ge\vol(U)/3 .
\]

To count the cells, consider the positive semidefinite matrix $D^{-1/2}KD^{-1/2}$. Its trace is at most $2n/t$, since $1/d_v\le 2/t$ and each retained column $j$ contributes $\sum_{v\in U}Y_{vj}^2/\mu_j\le1$ to the trace of $K$. For each retained cell $P$ the normalized indicator $D^{1/2}\ind_P/\sqrt{\vol(P)}$ has Rayleigh quotient $K(P,P)/\vol(P)\ge1/2$ in the normalized matrix. These indicators are orthonormal because their supports are disjoint. Their Rayleigh quotients sum to at most the trace, giving at most $4n/t$ retained cells per round.

Remove the retained cells and repeat on the remaining $U$, again using all columns $j\in W$. Each round reduces the remaining volume by a factor of at least $3/2$. Since the initial volume is at most $n^2$ and each nonempty remainder has volume at least one, at most $10q$ rounds suffice. This gives at most $r_0$ cells.

\paragraph{Counting errors.}
For binary $x$, deleting terms to the outside of a part can only decrease the magnitude of each Laplacian coordinate because all differences from the same vertex have the same weak sign. Thus
$\left|(L_P x)_v\right|\le\left|(L_K x)_v\right|$ on $P$.
Write $\bar x_P=d_P^\top x/\vol(P)$ with $x$ restricted to $P$. The stopping inequality and Cauchy--Schwarz applied to $(x-\bar x_P\ind)^\top L_P x$ give
\[
  \sum_{v\in P} d_v(x_v-\bar x_P)^2
  \le \eta^{-2}\sum_{v\in P}(L_Px)_v^2/d_v .
\]
For the analysis, assign each retained cell the bit of larger total weight under $x$, choosing either bit in a tie. If the other bit has weight $m$, the left side is $m(1-m/\vol(P))\ge m/2$. Each vertex assigned the wrong bit has weight at least $t/2$. Summing over the retained cells and using the bound on $L_Kx$ gives at most $80\eta^{-2}h^2n/t^2$ errors in one round. Summing over $10q$ rounds and substituting $\eta$ gives the claimed bound $k$. No step constructing the cells depends on $x$.
\end{proof}

\subsection{Simultaneous location by annihilating polynomials}
\begin{lemma}[Error location]\label{lem:locate}
Given $Q$ and the sketches, one can find in polynomial time $Z\subseteq W$ of size at most $t/10$ such that every $P\setminus Z$, $P\in Q$, lies in one component of $G_i-F_i$ whenever it is nonempty. The real space of vectors satisfying \eqref{skew} that are constant on each $P\setminus Z$ has dimension at most $r=|Q|$.
\end{lemma}
\begin{proof}
For every bucket $j$ the vector of moments $m_j(y)=VM_A(y)\chi_j$ is available by the sketch identity. Over $\F_p$, find a nonzero polynomial $\Lambda_j(X)=\sum_{d=0}^{rk}p_d X^d$ satisfying
\[
 \sum_{d=0}^{rk}p_d\,m_j(\ind_P)_{d+i}=0
 \qquad(P\in Q,\quad 0\le i<k).
\]
There are $rk$ equations in $rk+1$ unknowns, and all indices are available by \eqref{sizes}. Let $Z$ consist of those vertices $v$ for which $\Lambda_j(v)=0$ in at least $\ell t/2$ buckets $j$. Each nonzero polynomial has at most $rk$ roots, so counting vertex--bucket incidences gives $|Z|\le 2Rrk/(\ell t)\le t/10$.

Fix a true cut indicator $x$. By Lemma~\ref{lem:coarse} we can write $x=y+z$ with $y$ binary and constant on each cell and $T=\operatorname{supp}(z)$ of size at most $k$. Since $M_A(x)=0$, we have $M_A(y)=-M_A(z)$. For a bucket $j\notin\Gamma(T)$, no vertex in the bucket has a nonzero entry of $z$, so $\diag(z)\chi_j=0$. Hence
\[
 m_j(y)=-V\diag(z)A \chi_j .
\]
The equations defining $\Lambda_j$ hold with $y$ in place of $\ind_P$ because $y$ is a linear combination of the cell indicators. Substituting the displayed identity gives $\sum_{v\in T}v^i \Lambda_j(v)z_v(A\chi_j)_v=0$ for $0\le i<k$. Vandermonde independence on $T$ thus yields $\Lambda_j(v) z_v (A \chi_j)_v=0$ for each $v\in T$. The entry $(A\chi_j)_v$ counts the neighbors of $v$ in bucket $j$. A positive count stays nonzero modulo $p$, since $p>n$.

Fix $v\in T$. After peeling, $v$ has at least $t$ neighbors. Choose that many neighbors and apply expansion to their columns. Discard any bucket that also meets the error set. Since $k\le t/(r_0+1)$ and $r_0\ge 200q$, at least $(1-\epsilon)\ell t-\ell k\ge\ell t/2$ buckets remain. In each of them the neighbor count is nonzero, so $\Lambda_j(v)=0$. Consequently $T\subseteq Z$ for \emph{every} true cut. Two vertices in the same $P\setminus Z$ therefore agree on every component indicator and belong to the same component.

To prove the dimension bound, let $w$ be a real solution of~\eqref{skew} supported on $Z$. For every $j\notin\Gamma(Z)$ we have $\diag(w)\chi_j=0$, so $B\diag(w)A \chi_j=0$. The vector $\diag(w)A \chi_j$ is supported on $Z$. Since the columns of $B$ indexed by $Z$ are independent, $w_v(A\chi_j)_v=0$ for every $v\in Z$. Each such $v$ has at least $t$ neighbors meeting at least $(1-\epsilon)\ell t$ buckets, of which at most $\ell|Z|\le\ell t/10$ meet $Z$. Some bucket outside $\Gamma(Z)$ therefore has $(A\chi_j)_v>0$, forcing $w_v=0$. Thus $w=0$. Now take two solutions that are constant on each $P\setminus Z$. If they agree on the nonempty sets $P\setminus Z$, their difference is supported on $Z$ and must vanish. Thus at most $r$ cell values determine the entire solution, proving the dimension bound.
\end{proof}

For each cell $P$, merge the blocks meeting $P\setminus Z$. We keep all previous merges, including those involving vertices of $Z$. The lemma requires no new assignment for an exceptional vertex.
The dimension bound also applies to the real vectors we use in Section~\ref{sec:loop}. They need only satisfy~\eqref{skew} and be constant on the merged blocks.

\section{What a sparse cut reveals}\label{sec:sparse}
Suppose we are given $S\subseteq W$ and the promise that its directed crossing mass in $A$ is $m\le ct^2$. Section~\ref{sec:loop} explains how the decoder certifies this bound using the proxy. Let $C=M_A(\ind_S)$. Each crossing edge contributes $+1$ in one direction and $-1$ in the other, and all other entries are zero. Write $d_v^\times$ for the number of nonzeros in row $v$, the crossing degree of $v$.

Why restrict attention to edges of low crossing degree at both endpoints? Suppose we could recover one edge from every nonempty sparse cut of an arbitrary graph after the deletions, using only its sketches. Every singleton cut has directed mass at most $2(n-1)\le ct^2$. Trying the singleton cuts at vertices of positive degree would find an edge whenever the graph has one, contradicting the lower bound of~\cite{KPS} for subquadratic deterministic encodings. The following guarantee suffices for our decoder.

\begin{lemma}[Light endpoints]\label{lem:light}
The sketches allow deterministic polynomial-time recovery of a set $H$ with
\[
 \{v:d_v^\times\ge at\}\subseteq H\subseteq\{v:d_v^\times\ge .3at\}
\]
and of \emph{all} crossing edges with neither endpoint in $H$. No assertion is made about recovering edges incident to $H$.
\end{lemma}
\begin{proof}
We use $VCB^\top$ to identify possible high-degree centers. The parity information in $BCB^\top$ lets us recover edges away from these centers. Finally, we use $VCV^\top$ to recover edges lost through bucket collisions.

\paragraph{Identifying large degrees.}
For each bucket $j$, use Lemma~\ref{lem:mom} with $s=t$ to reconstruct $C\chi_j$ from $VC\chi_j$. Only buckets for which $C\chi_j$ has more than $t$ nonzeros can give an incorrect answer. Each nonzero of $C$ contributes to $\ell$ buckets, so the sum of the support sizes of $C\chi_j$ is at most $\ell m$. The number of unreliable buckets is therefore at most $\ell m/t\le\epsilon\ell at$.

For each vertex $v$, count the buckets in which the reconstructed entry in row $v$ is nonzero. With exact answers this count would equal $|\Gamma(N_\times(v))|$, where $N_\times(v)$ is the set of neighbors of $v$ across the cut. Indeed, in a fixed row all nonzero entries have the same sign and the counts are less than $p$. Incorrect answers can change the count by at most $\epsilon\ell at$.

Include $v$ in $H$ if its count is at least $.5\ell at$. If $d_v^\times\ge at$, expansion on $\lceil at\rceil$ of its crossing neighbors gives a count of at least $(1-2\epsilon)\ell at$. If $d_v^\times<.3at$, the count is below $(.3+\epsilon)\ell at$. These inequalities give both inclusions in the lemma.

\paragraph{Removing buckets that meet $H$.}
Start with $H^+=H$. As long as a vertex $v\notin H^+$ shares at least $\gamma\ell$ buckets with $H^+$, that is, $|\Gamma(v)\cap\Gamma(H^+)|\ge\gamma\ell$, add $v$ to $H^+$. Each added vertex contributes at most $(1-\gamma)\ell$ new buckets. Comparing this upper bound on $|\Gamma(H^+)|$ with expansion gives, at every intermediate size at most $2t$,
\[
 (1-\epsilon)|H^+|\le |H|+(1-\gamma)(|H^+|-|H|).
\]
Thus $(\gamma-\epsilon)|H^+|\le\gamma|H|$. Since $.3at|H|\le m\le ct^2$, the process cannot reach size $t/10$.

Write $B_*$ for $B$ restricted to columns outside $H^+$ and rows outside $\Gamma(H^+)$. By the stopping rule, each remaining column has lost fewer than $\gamma\ell$ buckets. Any set of $s\le2t$ remaining columns therefore meets at least $(1-\epsilon-\gamma)\ell s$ distinct remaining buckets. Restrict both indices of $BCB^\top$ to buckets outside $\Gamma(H^+)$. Every term involving a vertex of $H^+$ vanishes, so the restricted measurement modulo two is
\[
 B_* E B_*^\top,\qquad E=C[W\setminus H^+,W\setminus H^+]\pmod 2.
\]
We view $E$ as a binary matrix of ordered pairs. It has at most $ct^2$ ones and at most $at$ in each row or column, since $H^+$ contains every vertex of crossing degree at least $at$.

\paragraph{Product expansion.}
For $v\notin H^+$, write $\Gamma_*(v)=\Gamma(v)\setminus\Gamma(H^+)$. A single pair $(u,v)$ contributes to the parity checks in $\Gamma_*(u)\times\Gamma_*(v)$. We next bound how often different pairs contribute to the same check. The calculation uses both degree bounds on the support.

Let $\mathcal E$ be any set of $s$ ordered pairs outside $H^+$, where $1\le s\le5ct^2$, with at most $5at$ pairs in any row or column. We claim that the pairs of $\mathcal E$ together meet more than $.96\ell^2s$ distinct checks.

First, for each $(u,v)\in \mathcal E$, form the intermediate pairs $(u,j)$ with $j\in\Gamma_*(v)$. Apply the expansion bound for $B_*$ separately in each row $u$. Since each row has at most $5at\le2t$ entries, there are at least $(1-\epsilon-\gamma)\ell s$ distinct intermediate pairs. Let $\mathcal J$ be the set of buckets $j$ occurring with more than $t$ different vertices $u$. There are at most $\ell s$ intermediate pairs, so $|\mathcal J|\le\ell s/t$.

We discard the intermediate pairs with $j\in \mathcal J$ to ensure that the next expansion uses at most $t$ columns at a time. To bound the number discarded, let $X$ consist of the vertices $v$ with $|\Gamma(v)\cap \mathcal J|\ge\gamma\ell$. For any $X'\subseteq X$ of size at most $t$, expansion gives
\[
 (1-\epsilon)\ell |X'|\le |\Gamma(X')|\le |\mathcal J|+(1-\gamma)\ell|X'|.
\]
This implies $|X'|\le s/((\gamma-\epsilon)t)<t$, since $s\le5ct^2$. Thus $X$ cannot contain a $t$-element subset, and the bound applies to $X$ itself.

Each $(u,v)\in \mathcal E$ with $v\notin X$ contributes fewer than $\gamma\ell$ discarded intermediate pairs. Each $v\in X$ occurs as the second endpoint of at most $5at$ pairs of $\mathcal E$, each contributing at most $\ell$ discarded pairs. Altogether we discard at most $\gamma\ell s+5at\ell|X|<.0151\ell s$ intermediate pairs. For each remaining $j$, replace each $(u,j)$ by the checks $(i,j)$ with $i\in\Gamma_*(u)$. Expansion on at most $t$ choices of $u$ gives at least
\[
 (1-\epsilon-\gamma)(1-\epsilon-2\gamma-5a/(\gamma-\epsilon))\,\ell^2s
 > .96\ell^2s
\]
distinct checks. There are at most $\ell^2s$ incidences of pairs with checks. Each check met at least twice accounts for at least one incidence beyond the first. Fewer than $.04\ell^2s$ checks can therefore be met more than once, and more than $.92\ell^2s$ checks are met exactly once. Let $s_1$ count the pairs of $\mathcal E$ that each have more than $\ell^2/2$ such unique checks. The total number of unique checks is at most $s_1\ell^2+(s-s_1)\ell^2/2$, so $s_1>.84s$.

\paragraph{Capped bit flips.}
Lossless expanders have long been used for sparse recovery. Berinde et al.~\cite{BGIKS} showed how to recover sparse real vectors from expander measurements by $\ell_1$ minimization. Here the measurements are parities, and the unknown is a binary matrix with bounds on its row and column sums. We use the unique-neighbor principle of expander decoding~\cite{SS}.

For a binary estimate $\widehat E$ of $E$, the decoder can compute the \emph{syndrome}
\[
 B_*EB_*^\top+B_*\widehat E B_*^\top \quad\text{over }\F_2 .
\]
The first term is the observed parity matrix. A syndrome entry is one precisely when the corresponding check meets an odd number of positions where $E$ and $\widehat E$ differ.

Start with $\widehat E=0$. Allow at most $\lfloor4ct^2\rfloor$ ones in the estimate and at most $\lfloor4at\rfloor$ in each row and column. Test single bit flips, including deletions, and accept the first flip that respects these caps and strictly decreases the number of ones in the syndrome. Stop when no such flip exists.

Suppose the set $\mathcal E$ of errors in the current estimate is nonempty. The caps on $\widehat E$ and the bounds on $E$ imply $|\mathcal E|\le5ct^2$ and at most $5at$ errors in any row or column. We show that the caps allow us to flip at least half the errors. Every false positive can be deleted. In a row at its cap there are at least $\lfloor4at\rfloor-\lfloor at\rfloor\ge3\lfloor at\rfloor$ false positives and at most $\lfloor at\rfloor$ missing ones. Summing over these rows shows that the row caps block at most a third as many missing ones as there are false positives. The column caps satisfy the same bound. The total cap blocks at most another third, by the same calculation with $ct^2$ in place of $at$. The number of blocked errors is therefore at most the number of false positives. It is also at most the number of missing ones. The smaller of these two counts is at most $|\mathcal E|/2$.

By product expansion, more than $.84|\mathcal E|$ errors have more than $\ell^2/2$ unique checks each. At least one of these errors can be flipped within the caps. All its unique checks currently have parity one, and the flip changes at most $\ell^2$ checks altogether. It therefore turns more ones into zeros than zeros into ones. The search cannot stop with a nonempty error set, and at most $R^2$ strict decreases are possible. The decoder needs only the caps and the syndrome to test a flip.

\paragraph{Recovering edges lost when buckets were removed.}
We have recovered every crossing edge with both endpoints outside $H^+$. The cut $S$ determines the signs of the two entries of $C$ for each such edge. Let $C'$ be the matrix left after removing those entries. The decoder knows $VC'V^\top$ by subtracting their contributions from $VCV^\top$. It need not know $C'$ itself.

Every remaining nonzero pair meets $H^+$. For $u\in H^+\setminus H$ let $L_u$ be the Lagrange polynomial of degree less than $|H^+|$ that is one at $u$ and zero at the other labels of $H^+$. Write $\Psi(X)=\prod_{w\in H^+}(X-w)$. From the moment table the decoder evaluates
\[
 \sum_{v,w} L_u(v) C'_{vw} \Psi(w) w^i
 =\sum_{w\notin H^+} C'_{uw} \Psi(w) w^i,\qquad 0\le i<2t .
\]
Indeed, $\Psi(w)$ removes every term with $w\in H^+$. If $w\notin H^+$, a nonzero entry requires $v\in H^+$, where $L_u$ selects exactly $v=u$. The left side is a linear combination of the known bivariate moments. Since $u\notin H$, its crossing degree is below $at<t$. Lemma~\ref{lem:mom} therefore recovers the weights $C'_{uw}\Psi(w)$ exactly. Divide each recovered weight by the nonzero factor $\Psi(w)$ and subtract the contributions of both directions of the edge from the moment table.

Every remaining pair avoiding $H$ now has both endpoints in $H^+\setminus H$. Write $C''$ for the corresponding residual matrix. If $H^+\setminus H$ is empty, the recovery outside $H^+$ already includes every required edge. Otherwise, for $u,v\in H^+\setminus H$, the decoder computes
\[
 \sum_{i,j} L_u(i)C''_{ij}L_v(j)=C''_{uv}
\]
by multiplying $VC''V^\top$ on the left and right by the coefficient vectors of $L_u$ and $L_v$, padded with zeros. Both polynomials vanish on $H$. On $H^+\setminus H$ they select the desired row and column. All test polynomials used above have degree at most $4t$ because $|H^+|<t/10$ and $i<2t$. This interpolation step accounts for vertices that were added to $H^+$ only because they shared buckets with other vertices.
\end{proof}

\section{The adaptive decoder}\label{sec:loop}
\subsection{Separation and threshold cuts}
Fix a level $i$ with nonempty core $W$. The decoder maintains a partition $\mathcal P$ of all $n$ vertices. Our invariant is that every block lies in one component of $G_i-F_i$. A \emph{pass} examines the ordered pairs $(u,v)$ of vertices in $W$ that lie in distinct blocks, stopping early if the partition changes.

For each pair we test a necessary condition for a true cut to separate $u$ from $v$. We call $u$ and $v$ the \emph{anchors} because we prescribe the values $x_u=1$ and $x_v=0$. The test can return a rational vector $x$ on $W$, called a \emph{witness}, satisfying
\begin{align}
 &x_u=1,\quad x_v=0,\quad x\text{ is constant on each block restricted to }W,\quad \mathcal C(x)=0,\nonumber\\
 &-\delta\le x_w\le1+\delta,\quad \delta=1/(4n),\qquad
 \|g^Y(x)\|_2^2\le h^2 n+n . \label{pair}
\end{align}
The other possible outcome is a rejection. To reject, the test must certify that no vector satisfies the same affine equalities together with the tighter bounds $0\le x_w\le1$ and $\|g^Y(x)\|_2^2\le h^2n$. We call a vector meeting these tighter conditions a \emph{tight witness}.

\paragraph{Why a rejection justifies a merge.}
Suppose $u$ and $v$ were in different components of $G_i-F_i$. The indicator of the component containing $u$, restricted to $W$, would have the prescribed anchor values. It would be constant on every block by the invariant and would satisfy \eqref{skew} because no edge crosses this cut. Its variation in $A$ is zero, so \eqref{coarea} gives the tighter bound on its variation in $Y$. This indicator would therefore be a tight witness. A rejection rules out that possibility, so $u$ and $v$ must be connected in $G_i-F_i$. The decoder then merges the two blocks containing them.

A returned witness need not be a component indicator. As the star in Section~\ref{sec:encode} illustrates, even connected vertices can have different values in a fractional solution. We use such a witness to select cuts to examine.

\paragraph{A linear program for the test.}
Keep the exact affine equalities in \eqref{pair} and impose $0\le x_w\le1$. To bound the variation, introduce variables satisfying
\[
 0\le d_{ij}'\le1,\qquad d_{ij}'\ge\pm(x_i-x_j),\qquad
 s_i=\sum_jY_{ij}d_{ij}',\qquad z_i\ge 2\tau  s_i-\tau ^2\quad(0\le \tau \le n,\ \tau \in\mathbb Z).
\]
Also require $\sum_i z_i\le h^2n$. A tight witness extends to a feasible solution by setting $d_{ij}'=|x_i-x_j|$ and $z_i=s_i^2$, so infeasibility justifies rejection. Conversely, in any feasible solution $g_i^Y(x)\le s_i\le n$. Taking $\tau $ to be the integer nearest to $s_i$ in the last inequality gives
\[
 z_i\ge s_i^2-(s_i-\tau )^2\ge s_i^2-1/4 .
\]
Summing over the core gives $\|g^Y(x)\|_2^2\le h^2 n+n/4$, which suffices for \eqref{pair}. Section~\ref{cost} gives a direct iterative implementation with an explicit bound on the number of steps.

\paragraph{Which cuts to inspect.}
Given a witness $x$, sort the distinct coordinate values strictly between $0$ and $1$ and adjoin the endpoints $0$ and $1$. For each gap between consecutive values, take its midpoint $s$ and form $S=\{w:x_w>s\}$. The cut stays the same throughout the gap. Each cut keeps every child block together because $x$ is constant on the current blocks.

The decoder skips a cut if its directed $Y$-mass exceeds $8hn$. For every other cut, \eqref{coarea} bounds the directed mass in $A$ by $8hn+hn=9hn\le ct^2$. We can therefore apply Lemma~\ref{lem:light}. If a recovered edge joins distinct blocks, the decoder merges those blocks.

\paragraph{When to finish a level.}
As soon as two blocks merge, start a new pass with the updated partition. If the decoder examines every eligible pair without merging any blocks, it finishes level $i$. This includes the case in which no eligible pair remains. Each restart reduces the number of blocks by at least one, so at most $n$ passes are needed, including the last pass. We next prove that at this point the blocks are exactly the components of $G_i-F_i$.
Algorithm~\ref{alg:decoder} summarizes the procedure.

\begin{figure}[ht]
\centering
\begin{minipage}{.97\linewidth}
\hrule\medskip
\textbf{Algorithm 1.} Component decoding from the message and a valid failure set
\begin{enumerate}
\setlength{\itemsep}{3pt}
\item Set $F_0=F$ and compute $F_{i+1}=F_i\cap M_i$ in order. Initialize $\mathcal P$ to singletons at the empty terminal level.
\item For levels in reverse order, save the child partition and perform the following steps.
\begin{enumerate}
\item Subtract the measurements of $F_i$. As each low-degree vertex is peeled, merge its block with the blocks of its remaining neighbors. Keep all vertices in $\mathcal P$. If the core is empty, continue to the next level.
\item Compute $Y$ on the core. Find $Q$ and $Z$ by Lemmas~\ref{lem:coarse} and~\ref{lem:locate}. For each cell $P\in Q$, merge the blocks meeting $P\setminus Z$.
\item Examine each ordered pair $(u,v)$ in the core whose vertices lie in distinct blocks. If the test in \eqref{pair} rejects, merge the blocks of $u$ and $v$. Otherwise sweep the returned witness. For each cut passing the mass test, apply Lemma~\ref{lem:light} and merge the blocks joined by the recovered edges.
\item Restart step (c) as soon as $\mathcal P$ changes. If step (c) ends without a merge, proceed to the next level.
\end{enumerate}
\item Return $\mathcal P$, for instance by labeling each vertex by the smallest vertex of its block.
\end{enumerate}
\hrule
\end{minipage}
\refstepcounter{algorithmcounter}\label{alg:decoder}
\end{figure}

\subsection{Simultaneous control of the witnesses}
A different witness may maximize the variation at each vertex. We need to bound the sum of the squares of these separate maxima. Summing the squared norm bounds for all witnesses would introduce a factor of up to $n^2$, one for each ordered pair. Lemma~\ref{lem:row} replaces that factor by the dimension bound $r$ from Lemma~\ref{lem:locate}. We use the standard identity that the diagonal entries of an orthogonal projector, also called leverage scores, sum to its rank. The step that allows us to use this identity here is to fix the signs in each row separately.

\begin{lemma}[Row maxima]\label{lem:row}
Let $\mathcal X$ be a nonempty finite family of real vectors in a subspace of dimension at most $r$. For a fixed nonnegative matrix $A$, define $g^A$ as in Section~\ref{sec:encode}. Then
\begin{equation}\label{lev}
 \sum_w \left(\max_{x\in\mathcal X} g_w^A(x)\right)^2
 \le r\,\max_{x\in\mathcal X}\|g^A(x)\|_2^2.
\end{equation}
\end{lemma}
\begin{proof}
For each vertex $w$, choose $x^{(w)}\in\mathcal X$ maximizing $g_w^A(x)$. Use this witness to fix the signs in row $w$ of a single linear map $T$, defined by
\[
 (Tz)_w=\sum_v A_{wv}\operatorname{sign}(x^{(w)}_w-x^{(w)}_v)(z_w-z_v).
\]
For every $z$ we have $|(Tz)_w|\le g_w^A(z)$, with equality at $z=x^{(w)}$. Let $\Pi$ be the orthogonal projection onto $T(\operatorname{span}\mathcal X)$ and let $e_w$ be the $w$th coordinate vector. Since $Tx^{(w)}$ belongs to the image of $\Pi$, Cauchy--Schwarz gives
\[
 \left(\max_{x\in\mathcal X}g_w^A(x)\right)^2
 =\big|\langle\Pi e_w,Tx^{(w)}\rangle\big|^2
 \le \|\Pi e_w\|_2^2\,\max_{x\in\mathcal X}\|g^A(x)\|_2^2 .
\]
Summing over $w$ proves \eqref{lev}, since $\sum_w\|\Pi e_w\|_2^2=\tr\Pi\le r$.
\end{proof}

We call an edge of $A$ \emph{unresolved} if its endpoints lie in distinct current blocks. We first show that a small set of vertices meets every unresolved edge. We then use the sketch equations to rule out even those edges.
\begin{lemma}[A small vertex cover]\label{lem:cover}
If the decoder completes a pass without merging any blocks, the unresolved edges have a vertex cover of size at most $t/10$.
\end{lemma}
\begin{proof}
If all vertices of $W$ lie in one block, there are no unresolved edges, so the empty set is a vertex cover. Otherwise at least one ordered pair was tested. No test rejected, since a rejection would have caused a merge. Let $\mathcal X$ be the nonempty family of witnesses returned during this pass, one for each ordered pair in distinct blocks.

All witnesses are constant on the same blocks because the partition did not change during the pass. They also satisfy \eqref{skew}, so Lemma~\ref{lem:locate} puts them in a common subspace of dimension at most $r$. For each $x\in\mathcal X$, the bounds in \eqref{pair} give $\|g^Y(x)\|_2\le2h\sqrt n$ and $\max x-\min x\le 1+2\delta$. Thus \eqref{coarea} gives $\|g^A(x)\|_2\le 6h\sqrt n$. Applying Lemma~\ref{lem:row} yields
\[
 \sum_w\left(\max_{x\in\mathcal X}g_w^A(x)\right)^2\le36rh^2n.
\]
Let $U_*$ consist of the vertices $w$ for which $\max_{x\in\mathcal X}g_w^A(x)\ge at/100$. Each such vertex contributes at least $(at/100)^2$ to the sum. Since $r\le r_0$, the last inequality of~\eqref{sizes} gives $|U_*|\le t/10$.

Suppose an unresolved edge $uv$ had both endpoints outside $U_*$. Consider the witness $x$ returned for the ordered pair $(u,v)$. Every threshold in $(0,1)$ separates $u$ and $v$. We show that some threshold gives a cut that the decoder processes and on which neither endpoint is marked by Lemma~\ref{lem:light}.

The integral of the directed $Y$-mass over $(0,1)$ is at most $\sum_w g_w^Y(x)\le2hn$ by Cauchy--Schwarz. Hence the mass exceeds $8hn$ on a set of length at most $1/4$. At $u$, the integral of the crossing degree in $A$ is at most $g_u^A(x)<at/100$. By Markov's inequality, the degree reaches $.3at$ on a set of length at most $1/30$. The same bound holds at $v$.

Since $1/4+2/30<1$, some threshold outside these three sets differs from every coordinate of $x$. The cut is constant throughout the gap containing that threshold. At the midpoint tested by the decoder, the mass test therefore passes and both endpoints have crossing degree below $.3at$. Lemma~\ref{lem:light} recovers $uv$, which would have forced a merge. This contradiction proves that $U_*$ meets every unresolved edge.
Only the proxy mass is used to decide whether to process a cut. The decoder never has to compute $A$, the true crossing degrees, or the set $U_*$.
\end{proof}

The next argument adapts the vertex-cover method of Khanna, Putterman and Sudan~\cite[proof of Lemma~4.2, using Lemmas~4.4 and~4.5]{KPS}. They force a small cover for the support of a sparse skew-symmetric matrix and use a second sketch to exclude edges leaving the cover. Independence on the cover then rules out the remaining entries.

Here Lemma~\ref{lem:cover} supplies one cover for the entire family of witnesses. The entries arising from a fractional witness can have different signs in the same row. To control cancellation, we choose the witness whose anchors are the endpoints of the proposed edge. Its contribution is exactly one, whereas every negative contribution has magnitude at most $\delta$.

\begin{lemma}[Eliminating the cover]\label{lem:finish}
If the decoder completes a pass without merging any blocks, no unresolved edge remains.
\end{lemma}
\begin{proof}
Let $U_*$ be the cover from Lemma~\ref{lem:cover}. Enlarge this set by including every vertex $v$ for which each bucket containing $v$ also contains a vertex of $U_*$. Denote the enlarged set by
\[
 \overline U=\{v\in W:\Gamma(v)\subseteq\Gamma(U_*)\}.
\]
Then $U_*\subseteq \overline U$ and $\Gamma(\overline U)=\Gamma(U_*)$. In particular $|\overline U|<t$. Otherwise $t$ vertices of $\overline U$ would touch at least $(1-\epsilon)\ell t$ buckets by expansion, whereas $|\Gamma(U_*)|\le\ell |U_*|\le\ell t/10$.

For any witness $x$, the entry $M_A(x)_{uv}=(x_u-x_v)A_{uv}$ can be nonzero only on unresolved edges, since $x$ is constant on each block. We use this observation twice.

\paragraph{Edges leaving $\overline U$.}
Suppose an unresolved edge $uv$ joined $u\in \overline U$ to $v\notin \overline U$. Use the witness for $(u,v)$, so $x_u=1$ and $x_v=0$. Since $v\notin \overline U$, some bucket $j\in\Gamma(v)$ does not belong to $\Gamma(\overline U)$. Thus bucket $j$ contains $v$ and no vertex of $\overline U$. In particular, no vertex in bucket $j$ belongs to the cover $U_*$.

Consider the vector $y=M_A(x)\chi_j$. A nonzero entry $y_w$ requires an unresolved edge from $w$ to a vertex in bucket $j$. Since $U_*$ covers that edge, $w$ must belong to $U_*$. Hence $y$ is supported on $U_*\subseteq \overline U$. By \eqref{skew}, $By$ is column $j$ of the zero matrix $BM_A(x)B^\top$. The columns of $B$ indexed by $\overline U$ are linearly independent because $|\overline U|<t$. The only vector supported on those indices that satisfies $By=0$ is therefore $y=0$.

On the other hand,
\[
 y_u=\sum_{w:\,j\in\Gamma(w)} A_{uw}(1-x_w)
 \ \ge\ 1-(n-1)\delta>0 .
\]
The term for $v$ equals $1$, and every other term is at least $-\delta$ by \eqref{pair}. The contradiction rules out every unresolved edge leaving $\overline U$.

\paragraph{Edges inside $\overline U$.}
Every unresolved edge meets $U_*\subseteq \overline U$, so both endpoints must now lie in $\overline U$. Let $B_{\overline U}$ consist of the columns of $B$ indexed by $\overline U$. For each witness $x$, the matrix $M_A(x)$ is zero outside $\overline U\times \overline U$. Thus \eqref{skew} reduces to
\[
 B_{\overline U}\,M_A(x)[\overline U,\overline U]\,B_{\overline U}^\top=0 .
\]
The columns of $B_{\overline U}$ are independent. Multiplying on the left by a left inverse of $B_{\overline U}$ and on the right by its transpose gives $M_A(x)[\overline U,\overline U]=0$. If an unresolved edge $uv$ remained, the witness for $(u,v)$ would give $M_A(x)_{uv}=1$. Hence no such edge exists.
\end{proof}

\begin{proof}[Proof of Theorem~\ref{thm:main}]
We prove by induction in decreasing order of $i$ that the decoder finishes level $i$ with the component partition of $G_i-F_i$. At the terminal level the graph has no edges and the decoder starts with one block per vertex.

\paragraph{Each block lies in one component.}
By induction the initial blocks at level $i$ are the components of $G_{i+1}-F_{i+1}$. Every path in that graph is also a path in $G_i-F_i$, so these blocks satisfy the invariant. Peeling only joins blocks along edges of $G_i-F_i$. Lemma~\ref{lem:locate} shows that all vertices of a nonempty $P\setminus Z$ lie in a single component, which justifies joining the blocks meeting that set. During a pass, a rejection proves that the two anchors are connected, as shown in Section~\ref{sec:loop}. Each edge returned by Lemma~\ref{lem:light} also joins two vertices of the same component. Thus every operation preserves the invariant.
\paragraph{Each component lies in one block.}
Consider an edge of $G_i-F_i$. If either endpoint was peeled, the decoder joined the endpoints when it peeled the first one. Otherwise both endpoints are in $W$, and Lemma~\ref{lem:finish} shows that they lie in the same block at the end of the last pass. Following a path now shows that every pair of connected vertices lies in one block.

This completes the induction. At level zero the decoder returns $\cc(G-F)$. The output consists only of component labels.
The proof applies to both choices of probes. For the explicit probes, Section~\ref{sec:message} gives the message bound in Theorem~\ref{thm:main}, and Proposition~\ref{prop:resources} proves the polynomial time bounds. The same decoding bound holds for the shorter message obtained with unrestricted preprocessing.
\end{proof}

\section{Finite arithmetic and resource bounds}\label{cost}
The proxy fit allows small errors in degrees and operator norm. The anchor test must satisfy its affine equations exactly. For example, Lemma~\ref{lem:finish} uses $By=0$ and column independence to deduce $y=0$. An approximate equality would not justify this deduction.

\paragraph{Deterministic choices.}
Several operations can have more than one valid outcome. For example, two vertices may both be eligible for peeling, or several bit flips may decrease the syndrome weight. To make the encoder and decoder fixed algorithms, we specify an order for these choices. Use the smallest eligible vertex label, examine ordered pairs and matrix positions in lexicographic order, and take the first eligible pivot in index order. When solving linear equations by elimination and any solution suffices, set the free variables to zero. In a homogeneous system requiring a nonzero solution, set the first free variable to one and the others to zero. For finite fields use fixed polynomial representations, and order coefficient tuples lexicographically. Choose the smallest admissible prime $p$. Inspect the cuts in a threshold sweep in increasing threshold order. When splitting a part, take the smallest coordinate value that is a weighted median and try the positive part first. When rounding a value halfway between two grid points, choose the larger one. Choices made only in the proof, such as the maximizing witnesses in Lemma~\ref{lem:row}, require no computation.

\subsection{Fitting the nonnegative proxy}
Write $z=(Y,Y')$ for the current pair of matrices and $z_*=(A,A')$ for the unknown pair used in the analysis. Use the Euclidean norm on the combined entries of the matrices. Start with $z=0$. Return $z$ as soon as the degree and spectral inequalities of Section~\ref{sec:proxy} hold. Otherwise the decoder constructs a pair of matrices $\xi $ satisfying
\[
 \langle \xi ,z-z_*\rangle>1,\qquad \|\xi \|\le 3n .
\]
These bounds let us decrease the distance to $z_*$ without knowing either of its matrices.

If a row sum of $Y$ differs from its measured degree by more than one, use that row sum as a linear functional on $Y$, negating it if the sum is too small. The coefficient vector $\xi $ has norm at most $\sqrt n$. Its inner product with $z-z_*$ is the absolute degree discrepancy.

If all degrees pass the test, put $\mathcal R=Y-2Y'-J$. A violation of the spectral bound means that one of $(h_0+1)I\pm \mathcal R$ has a negative direction $w$, which we find by rational symmetric elimination. Put $\Pi_w=ww^\top/(w^\top w)$. If $w^\top \mathcal R w>(h_0+1)w^\top w$, take $\xi =(\Pi_w,-2\Pi_w)$. For a violation of the lower bound take $\xi =(-\Pi_w,2\Pi_w)$. In both cases $\|\xi \|=\sqrt5$. Since $\|A-2A'-J\|_{\op}\le h_0$, the two Rayleigh quotients in direction $w$ differ by more than one, with the sign chosen so that $\langle \xi ,z-z_*\rangle>1$.

Set $\alpha=1/(16n^2)$ and subtract $\alpha \xi $ from $z$. Project the result onto the set of symmetric pairs with entries in $[0,1]$ and the prescribed zeros. This amounts to averaging reflected entries, clipping to the interval, and imposing the zeros. Finally, round symmetrically to the nearest multiple of $1/(10^4n^8)$ in the interval. The subtraction alone decreases the squared distance by at least $\alpha$, since
\[
 \|z-\alpha \xi -z_*\|^2-\|z-z_*\|^2
 = -2\alpha\langle \xi ,z-z_*\rangle+\alpha^2\|\xi \|^2\le-\alpha .
 \]
Projection cannot increase the distance to $z_*$ because $z_*$ belongs to the set onto which we project. Rounding changes the pair by at most $2n/(10^4n^8)$ in norm. The distance between any two pairs in the box is at most $2n$, so rounding changes the squared distance by less than $\alpha/2$. Each unsuccessful test therefore decreases the squared distance by at least $\alpha/2$. The initial squared distance is at most $2n^2$, and $100n^4\alpha/2>2n^2$. The decoder must find an acceptable pair within $100n^4$ steps.

\subsection{A direct implementation of the anchor test}
We give an iterative test so that the running time can be bounded directly. It returns a witness satisfying \eqref{pair} with the stronger variation bound $h^2 n+1$, or certifies that no tight witness exists.

First solve the affine equalities in \eqref{pair} by elimination. If they are inconsistent, reject. Otherwise let $x$ be the orthogonal projection of zero onto their solution space. At the start of each iteration, reject if $\|x\|_2>3\sqrt n$. To see why this is valid, suppose there is a tight witness $x_*$. Then $\|x_*\|_2\le\sqrt n$, and the initial projection gives $\|x-x_*\|_2\le\sqrt n$. The updates below only decrease this distance, so every iterate would have norm at most $2\sqrt n$.

If $x_i>1+\delta$, take $b=e_i/\delta$. If $x_i<-\delta$, take $b=-e_i/\delta$. In either case the bound $0\le (x_*)_i\le1$ implies $\langle b,x-x_*\rangle>1$. If all coordinates are in the enlarged box, test the variation. Return $x$ if $f(x)=\sum_i g_i^Y(x)^2\le h^2n+1$. Otherwise use the subgradient
\[
 b=2\sum_i g_i^Y(x)\sum_j Y_{ij}\operatorname{sign}(x_i-x_j)(e_i-e_j),
 \qquad \operatorname{sign}(0)=0 .
\]
Write $v^{(i)}$ for the inner sum. It is a subgradient of $g_i^Y$ at $x$. Since squaring is convex and nondecreasing on the nonnegative reals, $\langle b,x-x_*\rangle\ge f(x)-f(x_*)>1$.

To bound the norm of $v^{(i)}$, put $\sigma_{ij}=Y_{ij}\operatorname{sign}(x_i-x_j)$. The $i$th coordinate of $v^{(i)}$ is $\sum_{j\ne i}\sigma_{ij}$, and each other coordinate $j$ is $-\sigma_{ij}$. Since $|\sigma_{ij}|\le1$,
\[
 \|v^{(i)}\|_2^2
 =\left(\sum_{j\ne i}\sigma_{ij}\right)^2+\sum_{j\ne i}\sigma_{ij}^2
 \le (n-1)^2+(n-1)=n(n-1).
\]
Thus $\|v^{(i)}\|_2<n$. In the enlarged box, $|x_i-x_j|\le 1+2\delta\le 3/2$, so $g_i^Y(x)\le 3n/2$. The triangle inequality gives
\[
 \|b\|_2\le 2\sum_i g_i^Y(x)\,\|v^{(i)}\|_2\le 3n^3,
 \qquad
 \|b\|_2^2\le 9n^6 .
\]
For a coordinate violation, $\|b\|_2=1/\delta=4n\le 3n^3$ since $n\ge2$. In both cases the descent argument below uses only $\|b\|_2^2\le100n^6$, as in the formal proof.

For example, take $Y$ to be the adjacency matrix of a complete graph of even order and let $x$ be the indicator of half the vertices. Then $g_i^Y(x)=n/2$ for every $i$, so the formula gives $b_i=n^2(2x_i-1)$ and $\|b\|_2^2=n^5$. This illustrates the size of the subgradient on the box alone, without imposing the affine equalities.

Set $\alpha=1/(200n^6)$. Subtract $\alpha b$, round each coordinate to the grid of mesh $1/(10^6 n^{12})$, and then project exactly onto the affine solution space. If a tight witness $x_*$ exists, the decrease before rounding is
\[
 \|x-x_*\|_2^2-\|x-\alpha b-x_*\|_2^2
 =2\alpha\langle b,x-x_*\rangle-\alpha^2\|b\|_2^2
 >2\alpha-100n^6\alpha^2=\tfrac32\alpha .
\] The point before rounding is within $\sqrt n$ of $x_*$ by induction. The rounding error has norm at most $\rho=\sqrt n/(10^6n^{12})$, so the squared distance increases by at most $2\sqrt n\,\rho+\rho^2<\alpha/2$. Projection fixes $x_*$ and cannot increase the distance to it. Since the initial squared distance is at most $n$ and $500n^7\alpha>n$, the decoder can reject after $500n^7$ unsuccessful iterations.

The order of rounding and projection matters. If $Nx=u_0$ consists of a maximal independent set of the original equations, the projection adds $N^\top(NN^\top)^{-1}(u_0-Nx)$ to $x$. Projecting last restores every affine equality, including \eqref{skew}. Moreover, each projection starts from the same grid, so a common denominator for all iterates is the grid denominator times $|\det(NN^\top)|$. This denominator has polynomial bit length and does not grow with the number of iterations.

\subsection{Bit complexity}\label{sec:bits}
The message length was counted in Section~\ref{sec:message}. We now give a uniform implementation of the algorithms described above. The main issue is the growth of rational numbers during elimination and repeated projections. We use the iterative anchor test of Section~7.2, so we do not need a linear programming subroutine.

Count a scalar operation as an arithmetic operation, comparison, rounding, read or write on integers, rationals or field elements. We include the cost of representing and accessing these scalars at the end. For a rational, the width bounds the bit lengths of both numerator and denominator. We use explicit common denominators for sums and reduce fractions after division. Norm tests use squared quantities. All estimates below concern sufficiently large $n$, for which $R,\ell,4t+1\le n$.

\begin{lemma}[Elimination and negative directions]\label{lem:elim}
Let an integer matrix have $O(n^2)$ rows, $O(n)$ columns and entries of at most $w$ bits. Rank, independent original rows and consistency of an augmented system can be computed with $O(n(w+q))$-bit scalars. For a symmetric matrix of order at most $n$, one can test positive semidefiniteness and, if the test fails, return an integer negative direction of the same width. Each task takes $O(n^4)$ scalar operations. An adjugate can be computed in $O(n^5)$ operations within this width bound.
\end{lemma}
\begin{proof}
Every minor of order $j$ has absolute value at most $j!\,2^{jw}$ by the determinant expansion. After choosing a nonsingular pivot block $U$ of the original matrix, each entry of the remaining Schur complement is a bordered minor divided by $\det U$. Indeed,
\[
 d-v^\top U^{-1}u
 =\det\begin{pmatrix}U&u\\v^\top&d\end{pmatrix}\big/\det U .
\]
This also applies after row and column permutations. Each scalar update combines only a constant number of these fractions before reduction. Their widths, including the temporary products, are $O(n(w+q))$. Record the original pivot indices to select independent rows. A rectangular elimination takes $O(n^4)$ operations. In the square case a determinant takes $O(n^3)$, since each partial product of pivots is a signed minor. Computing the cofactors separately gives the adjugate bound.

For a symmetric test, a negative diagonal entry gives a coordinate direction. Otherwise pivot symmetrically on a positive diagonal entry while one exists. If all diagonals vanish but some off-diagonal entry $a_{ij}$ is nonzero, take $v=e_i-\operatorname{sign}(a_{ij})e_j$. Its quadratic form is $-2|a_{ij}|$. A zero remainder certifies positive semidefiniteness because all eliminated pivots were positive.

To lift a negative direction $v$ of the remainder, let $U$ be the eliminated principal block and $L$ the original block joining it to the remaining indices. The vector $(-U^{-1}Lv,v)$ has the same quadratic form in the original matrix. When $U$ is empty we just use $v$. Otherwise multiply by $\det U$ and use Cramer's rule. The right side $-Lv$ combines at most two original columns, so the same minor bound applies. At most $n$ additional determinant evaluations suffice.
\end{proof}

\begin{lemma}[Widths of the subroutines]\label{lem:width}
Each row bounds the width and operation count for one call to the indicated subroutine. The bounds also hold when an anchor test rejects.
\begin{center}\normalfont\small
\begin{tabular}{@{}lrr@{}}
\toprule
Unit & Scalar width in bits & Scalar operations \\
\midrule
Signing all matchings at a level & $O(q^2)$ & $O(n^4 q)$ \\
Peeling and computing the error set at a level & $O(q)$ & $O(n^5)$ \\
One proxy iteration & $O(nq)$ & $O(n^4)$ \\
One spectral test and split, including the sweep & $O(n^2q)$ & $O(n^4)$ \\
Setting up one anchor test & $O(nq)$ & $O(n^5)$ \\
One iteration of that test & $O(nq)$ & $O(n^2)$ \\
Recovery on one sparse cut & $O(q)$ & $O(n^7)$ \\
\bottomrule
\end{tabular}
\end{center}
\end{lemma}
\begin{proof}
\emph{Signing.}
A signed adjacency matrix has entries of absolute value at most one. Each entry of its $j$th power has magnitude at most $n^{j-1}$ for $j\ge1$, and the trace is at most $n^j$ in absolute value. We use $j\le2q$, so $O(q^2)$ bits suffice even for the partial sums. For each of at most $n$ matchings we can compute both powers by $O(q)$ dense matrix multiplications.

\smallskip\noindent
\emph{Peeling, error location and sparse recovery.}
Bucket counts and indices fit in $O(q)$ bits. Products that involve $V$ are reduced modulo $p$ and the binary checks use parity. A field inverse can be found by the Euclidean algorithm within this width. There are at most $n$ peeling steps, each with one moment solve and updates of two tables. The error-locating systems have $rk$ rows and $rk+1$ columns, both $O(n)$ by~\eqref{sizes}. There are at most $R$ such systems. Even forming the moment products separately for each bucket and cell takes $O(n^5)$ operations.

For one sparse cut, the moment solves, evaluations and interpolation use $O(n)$ systems or tables of order $O(n)$, with at most $O(n^3)$ operations for each. Bucket removal takes at most $n$ additions. The bit-flip procedure has at most $R^2$ successful steps and one final scan. In each scan at most $n^2$ trials are needed. Recomputing a syndrome by dense multiplication takes $O(n^3)$ operations per trial. This gives the stated $O(n^7)$ bound even without incremental updates.

\smallskip\noindent
\emph{Proxy fit.}
Put $\kappa=10^4 n^8$. At the start of each iteration all entries of the two matrices are multiples of $1/\kappa$. Clearing $\kappa$ in $(h_0+1)I\pm\mathcal R$ gives integer entries of $O(q)$ bits. Lemma~\ref{lem:elim} gives an integer direction $w$ with $O(nq)$ bits per coordinate. The denominator $w^\top w$ and the numerators of $ww^\top$ have $O(nq)$ bits. The update, averaging of reflected entries, clipping and rounding all fit in that width. Rounding restores the initial grid, so the denominators never accumulate. The degree test needs only sums on the same grid.

\smallskip\noindent
\emph{Cell construction.}
Write $Y_{vj}=y_{vj}/\kappa$. In one round let $\mathcal I$ be the retained columns and let $m_j=\sum_{v\in U}y_{vj}=\kappa\mu_j$. Each retained $m_j$ is an integer between $1$ and $n\kappa$. A common denominator of $K$ is
\[
 d_K=\kappa\prod_{j\in\mathcal I}m_j ,
\]
since the summand for $j$ is $y_{vj}y_{wj}/(\kappa m_j)$. Both $d_K$ and the scaled entries use $O(nq)$ bits. Within one round, every part uses the same $K$ and original weights. For the test on $P$ multiply the difference of the two sides by
\[
 d_K\,(\kappa\vol(P))\,8(100q)^2 .
\]
This clears all denominators, including that of $d_P d_P^\top/\vol(P)$, and gives entries of $O(nq)$ bits. Lemma~\ref{lem:elim} now supplies an integer direction of width $O(n^2q)$. Choose the median among its coordinates. Taking differences, squaring, sorting and comparing sweep weights preserve the width bound. The sweep threshold $\sqrt{2\eta}=\phi/2$ is rational. The matrix and the weights of all threshold cuts can each be computed in $O(n^3)$ operations.

\smallskip\noindent
\emph{Anchor setup.}
For buckets $j,k$ the coefficient of $x_v$ in entry $(j,k)$ of~\eqref{skew} is
\[
 B_{jv}(BA)_{kv}-(BA)_{jv}B_{kv}.
\]
It has absolute value at most $n$. Together with the block and anchor equations this gives $O(n^2)$ rows and at most $n$ unknowns. Check consistency by Lemma~\ref{lem:elim} and select independent original rows $Nx=u_0$. Set $G_N=NN^\top$ and $\Delta=\det G_N>0$. The entries of $G_N$ are at most $n^3$ in absolute value. The determinant and each entry of $\operatorname{adj}(G_N)$ have $O(nq)$ bits. Compute the adjugate once at the start of the test.

\smallskip\noindent
\emph{Anchor iterations.}
Let $M_{\rm grid}=10^6 n^{12}$. The exact projection of a rounded vector $z/M_{\rm grid}$ is
\[
 \frac{\Delta z+N^\top\operatorname{adj}(G_N)(M_{\rm grid}u_0-Nz)}
      {M_{\rm grid}\Delta}.
\]
Initially $z=0$. Every iterate that proceeds past the norm test has norm at most $3\sqrt n$. The bound $\|b\|_2\le3n^3$ holds whenever an update is made, even if no tight witness exists. Thus every newly rounded numerator is bounded in absolute value by $M_{\rm grid}(3\sqrt n+3\alpha n^3)+1$ and has $O(q)$ bits. This also bounds the input to a projection whose result is rejected at the next norm test.

Put $d_x=M_{\rm grid}\Delta$. The denominators of the entries of $g^Y(x)$ divide $\kappa d_x$, those of the variation subgradient divide $\kappa^2d_x$, and the squared variation has denominator dividing $(\kappa d_x)^2$. Sums can be formed over these denominators. The numerators have $O(nq)$ bits by the projection formula and the bounds on the entries. The projection needs only matrix--vector products after setup. The variation and its subgradient can be accumulated in a loop over vertex pairs, adding to two coordinates per pair. Hence each iteration takes $O(n^2)$ operations.
\end{proof}

\begin{proposition}[Uniform bit bounds]\label{prop:resources}
With the explicit probes the encoder uses $O(n^{12})$ bit operations. For either family, the decoder uses $O(n^{40})$ bit operations and $O(n^{12})$ temporary bits, in addition to the message, the query and the $O(n\log n)$ output.
\end{proposition}
\begin{proof}
We use sequential algorithms and give conservative bounds that allow even a scan of the active storage to locate a table entry. With $w$-bit operands, schoolbook multiplication and long division use $O(w^2)$ bit operations. Euclidean reduction takes $O(w)$ divisions, since the remainder decreases by at least a factor of two every two steps. Thus $O(w^3)$ bit operations and $O(w^2)$ scratch bits suffice per scalar operation. This includes exact comparison, rounding by integer division and reduction of fractions. Intermediates involving a constant number of operands need at most a constant multiple of the width.

\paragraph{Preprocessing.}
The parameter checks precede the construction of the probe matrices. Bit lengths and integer power comparisons suffice for the ceilings. For instance, compare cubes with $q^2$ to compute $\lceil q^{2/3}\rceil$ and fourth powers with $n^3$ to compute $\lceil n^{3/4}\rceil$. Even a parameter that fails a size check has $O(q^2)$ bits. If the checks fail, the encoder stores the adjacency matrix and the decoder uses ordinary graph search. This affects only finitely many $n$.

On the explicit branch, $\ell\le n$ and minimality of $d$ gives $\ell^d<n\ell\le n^2$. Represent $\F_\ell$ by binary polynomials modulo the first monic irreducible of degree $\log_2\ell$ in coefficient order. To construct the degree-$d$ extension, enumerate the $\ell^d$ monic candidates. A reducible polynomial has a monic factor of degree at most $\lfloor d/2\rfloor$. There are fewer than $2\ell^{\lfloor d/2\rfloor}\le 2n$ such nonconstant trial divisors per candidate. The base field can be constructed by the same procedure over $\F_2$. Each division takes $\poly(q)$ bit operations. Repeated squaring modulo the chosen polynomial, followed by evaluation at all $\ell$ seeds for each of the $n$ columns, also takes at most $n^3\poly(q)$ bit operations with indexed access. A prime in $(2n,4n)$ exists by Bertrand's postulate and can be found by trial division within that bound.

There are at most $2q$ levels. Lemma~\ref{lem:width} bounds the cost of signing, and the two stored products take $O(n^3)$ scalar operations per level. The encoder thus uses $n^4\poly(q)$ bit operations with indexed access. It can test one polynomial at a time and retain just the graph, tables, output and a constant number of matrix powers, using $n^2\poly(q)$ bits. Even charging a full scan per access gives $n^6\poly(q)=O(n^{12})$ bit operations. The alternative in Section~\ref{sec:searched} searches over hash families during preprocessing. The decoder reads the selected probes from the message.

\paragraph{Decoding.}
Per level, the proxy takes at most $100n^4$ iterations and the cell construction has $O(nq)$ spectral tests. The latter count follows because each round splits at most $n$ vertices into a binary tree of at most $2n-1$ parts. There are at most $n$ passes with at most $n^2$ ordered pairs per pass. Each anchor test uses $O(n^5)$ operations for setup and $O(n^7)$ iterations of $O(n^2)$ operations each. Each witness yields at most $n+1$ cuts. Even if we call sparse recovery on every cut, the number of scalar operations per level is bounded by
\[
 O\bigl(n^5+n^4 n^4+nq\,n^4+
 n^3(n^5+n^7 n^2)+n^4 n^7\bigr)=O(n^{12}).
\]
This also covers the following elementary operations. We can filter the failed pairs by scanning the endpoint list and the masks, merge blocks by scanning a label array, and order thresholds by pairwise comparisons. Each cut mass takes $O(n^2)$ operations on the proxy grid. The decoder can output one representative label per vertex. Including all levels gives $O(n^{13})$ scalar operations.

\paragraph{Storage and bit cost.}
The decoder processes one level, one pair and one threshold at a time. It reuses the working tables after each call. In particular, the witnesses used together in Lemma~\ref{lem:cover} need never be stored together. The affine table takes $O(n^3)$ scalars, the dense matrices take $O(n^2)$ each, and cofactors and candidate flips can be evaluated one at a time. Even retaining the tables for every bucket and cell would take at most $O(n^4)$ scalars.

Lemma~\ref{lem:width} gives width $O(n^2q)$, for which we use the looser allowance $w=O(n^5)$ in the following accounting. The stored values then take $O(n^4w)=O(n^9)$ bits. For consistency with the resource calculation in Section~\ref{sec:formal}, allow a separate $O(w^2)$ scratch area for each of $O(n^2)$ matrix entries. One such area can in fact be reused. The resulting upper bound, including this allowance, is
\[
 O(n^4 w+n^2 w^2)=O(n^{12})\quad\text{temporary bits}.
\]
The read-only message and query, as well as the output, also fit within this scan bound. Addresses and loop indices take $O(q)$ bits and fit within the scalar allowance. Even if each elementary bit operation requires a scan of $O(n^{12})$ bits, the total time is
\[
 O(n^{13}\,w^3\,n^{12})=O(n^{40}).
\]
All matrices computed after the query arrives use only the message and the query. No copy of the input graph is retained outside the encoding.
\end{proof}

\section{Formal verification and finite examples}\label{sec:formal}

We formalized a variant of the decoder in Lean~4 with Mathlib. The main results are \texttt{explicit\_counted}, \texttt{search\_counted} and \texttt{Certificate.both}, all in the \texttt{Connectivity} namespace. They identify the encoding and decoding procedures, establish correctness, and give the message lengths and bounds on the numbers of calls. The Lean proofs and reproduction scripts~\cite{YL} are available under the MIT License from Zenodo (\mbox{\url{https://doi.org/10.5281/zenodo.25266474}}).

\paragraph{What the decoder sees.}
The basic predicate \texttt{Solves} asserts that some encoder and decoder work at a given message length. For example, storing the adjacency matrix proves it with $n^2$ bits. The predicate alone places no restriction on how the decoder obtains its answer. The two counted theorems establish the stronger predicate \texttt{Counted} for all sufficiently large $n$. It requires the encoder to pack the specified measurements and the decoder to use the procedure \texttt{PassCount.bitQuery}. This procedure returns both the answer and the counts of the calls used to obtain it.

For each $n$ the functions are fixed before the graph and failures are supplied. Denote them by $\operatorname{Enc}_n$ and $\operatorname{Dec}_n$, and write $\operatorname{Dec}_n(m,F)(u,v)$ for the answer on a pair of vertices. For every simple undirected $G$ on $[n]$, every $F\subseteq E(G)$ and every $u,v\in[n]$, the required equivalence is
\[
 \operatorname{Dec}_n(\operatorname{Enc}_n(G),F)(u,v)\quad\Longleftrightarrow\quad
 \text{$u$ and $v$ are connected in $G-F$.}
\]
Reachability includes paths of length zero, so the equivalence specifies the entire partition, including isolated vertices. The proof follows the data through serialization, reconstruction of the probes, subtraction of the filtered failures and decoding from the last level to the first.

The theorem \texttt{Certificate.both} packages the adjacency-matrix fallback for every $n$ together with both large-$n$ constructions. It gives the two asymptotic message bounds of Section~\ref{sec:message}, an estimate for the work of constructing the explicit probes, and bounds on a weighted sum of the calls. The numerical cutoff in Section~\ref{sec:searched} is a separate calculation outside Lean.

\paragraph{Counting the calls.}
The formal decoder collects all proposed merges during a pass before taking their equivalence closure. Every proposed pair lies in a single component. By transitivity, combining the proposals preserves this property. A pass that changes the partition reduces the number of blocks. If no change occurs, Section~\ref{sec:loop} shows that the partition is complete. The formal loop can therefore run for $n$ passes per level, including idle passes after stabilization.

The formal sweep examines pairs of candidate endpoints and keeps just consecutive gaps. One potential gives at most $(n+1)^2$ candidate pairs and at most $n+1$ distinct gaps. With at most $2q$ levels and $n^2$ ordered vertex pairs per pass, the verified bounds are
\[
 \begin{array}{lr}
 \text{anchor searches}&2qn^3\\
 \text{candidate endpoint pairs}&2qn^3(n+1)^2\\
 \text{threshold cuts}&2qn^3(n+1).
 \end{array}
\]
Each tested cut gives at most one sparse recovery. These bounds count the lengths of the lists in a shared evaluation, even on malformed words. Correctness requires a valid message and query.

\paragraph{Choices in the formal construction.}
The proof uses the same invariants as the paper. Several implementation choices differ from the descriptions in Sections~\ref{sec:encode}--\ref{cost}.

\emph{Masks and labels.}
The formal construction groups pairs by the sum of their endpoint indices modulo $n$. Each group is a matching because a vertex has at most one partner with a given sum. The proof of the trace bound reflects a maximizing product of matrices and counts products with an even number of matching factors. Section~\ref{sec:encode} uses the Schatten inequality. The field labels can be any fixed injection of vertices into the field.

\emph{Peeling and cell construction.}
The formal decoder peels all vertices of degree below $t$ in a round. Every incident edge can be recovered from the sketches at the beginning of that round. The formal decoder computes the cell labels by rational arithmetic. Lean proves agreement with the real-valued construction on the proxy grid. The decoder uses the specified proxy and labeling procedures directly, even though auxiliary existence proofs also appear in the development.

\emph{Anchor search.}
The projected search uses the fixed limit $500n^7$ and keeps any accepted iterate unchanged. It omits the early norm rejection of Section~7.2. The tangent linear program provides an auxiliary feasibility argument. Lean separately proves the acceptance and rejection guarantees for the projected search.

\paragraph{Proxy construction and rounding.}
The proxy fit in Section~\ref{cost} uses a two-sided test on the degree of each vertex. The formal decoder imposes the lower bound $d_v\ge t/2$ directly. It projects a second time after rounding. Averaging two reflected entries can introduce a factor of two in the denominator, so the formal grid bound uses $2\cdot10^4n^8$. The spectral test works with a Gram matrix and uses a different rational direction. Put $\mathcal R=Y-2Y'-J$ and $T=h_0+1$. If $\|\mathcal R\|_{\op}>T$, rational elimination on $T^2 I-\mathcal R^\top\mathcal R$ produces $v$ with $\|\mathcal R v\|_2^2>T^2\|v\|_2^2$. Set
\[
 \Xi=\frac{2T(\mathcal R v)v^\top}{\|\mathcal R v\|_2^2+T^2\|v\|_2^2}.
\]
The arithmetic--geometric mean inequality gives $\|\Xi\|_{\mathrm F}\le1$, while
$\langle \Xi,\mathcal R\rangle_{\mathrm F}>T$. Since $\Xi$ has rank one, Cauchy--Schwarz gives
$\langle \Xi,\mathcal A\rangle_{\mathrm F}\le h_0$ whenever $\|\mathcal A\|_{\op}\le h_0$.
Taking $\mathcal A=A-2A'-J$ shows that $\langle \Xi,\mathcal R-\mathcal A\rangle_{\mathrm F}>1$. Thus the pair $(\Xi,-2\Xi)$ has norm at most $\sqrt5$ and satisfies the same inner product inequality used to prove progress in Section~\ref{cost}.

\paragraph{A denominator independent of the iteration count.}
Consider one consistent anchor system on a core of $m$ vertices. Let $N$ consist of a maximal independent set of rows of its integer coefficient matrix. By the projection formula in Section~\ref{cost}, projecting an integer vector gives coordinates with denominators dividing $\det(NN^\top)$. Since every iteration rounds to the same grid \emph{before} projecting, this determinant enters the common denominator only once. Lean proves that all iterates for that system share a nonzero integer denominator $d$ satisfying
\[
 |d|\le 2^\zeta,\qquad \zeta=20+12q+4qm.
\]
Every accepted coordinate has the form $z_i/d$ with $|z_i|\le 2^{\zeta+1}$. This bound also covers redundant equations.

\paragraph{Scope of verification.}
The project contains 15,334 lines of Lean source, including comments and blank lines, in 49 proof modules and their import root. In a clean build with Lean~4.19.0, kernel replay checked 2,462 logical declarations, including 1,596 theorem declarations. The theorem count includes generated lemmas and five additional proofs of repeated theorem signatures. The proofs use only propositional extensionality, classical choice and quotient soundness as axioms.

The formal resource calculation assigns weights to searches, candidate intervals, cuts and recoveries. Lean proves that the resulting sum is at most $1439n^{13}$. The weights are assumptions about the cost of the primitives. The abstract storage bound allows $O(n^4)$ stored values and $O(n^2)$ scratch areas of squared scalar width, as in Section~\ref{sec:bits}.

The formalization uses classical choices for some finite enumerations and mathematical functions over the reals. A machine-level proof would have to implement those choices uniformly, verify intermediate widths on every path and account for storage reuse and primitive costs. Proposition~\ref{prop:resources} gives the bit analysis for the algorithm in the paper. The Lean proof does not establish that proposition for an executable implementation.

\subsection*{Two small examples}
Seven supplementary test suites use exact arithmetic with reduced parameters to isolate steps of the decoder. We give two examples where omitting a step changes the conclusion. These tests exercise the indicated subroutines independently of the small-$n$ fallback.

\paragraph{A fractional witness on a star.}
Consider a star with leaves $1,\ldots,7$ and center $8$. Give the seven leaves the respective bucket sets
\[
 \{1,2\},\ \{1,4\},\ \{1,3\},\ \{2,3\},\ \{4,5\},\ \{4,6\},\ \{5,6\},
\]
and give the center buckets $\{7,8\}$. With all seven star edges present, the reduced test for anchors $(1,2)$ returned the following potential on the star.
\[
 x=(1,0,1,\tfrac13,1,1,\tfrac13,\tfrac23).
\]
Indeed, multiplying the leaf deviations $x_i-x_8$ by three gives $(1,-2,1,-1,1,1,-1)$. Their sum in each bucket is zero, which explains why the skew equations~\eqref{skew} allow the two connected leaves to take opposite anchor values. The first midpoint $1/6$ puts leaf $2$ alone on the low side of the star. The only crossing edge of the star is $\{2,8\}$, and the sparse recovery step returns it. The potential alone cannot tell us whether leaves $1$ and $2$ are disconnected. Sweeping its thresholds does establish that $2$ and $8$ belong together. We checked all $2^7$ choices of surviving star edges. In each case the pair loop returned the correct partition.

\paragraph{An edge lost to bucket collisions.}
In a 37-vertex example for Lemma~\ref{lem:light}, take $S=\{1,\ldots,19\}$. Only vertex $1$ is marked, so the decoder starts with $H^+=H=\{1\}$. With the parameters of this test, sharing one bucket with a vertex of $H^+$ suffices for inclusion in $H^+$. The first round adds $2$ because it shares a bucket with $1$. The second round adds $20$ because it shares a different bucket with $2$. The process stops at $H^+=\{1,2,20\}$. Of the seven crossing edges avoiding $H$, the exterior parity decoder recovers four. Interpolating from $H^+\setminus H$ to the exterior restores $\{2,21\}$ and $\{3,20\}$. The edge $\{2,20\}$ has both endpoints in $H^+\setminus H$ and requires the final interpolation. Both $2$ and $20$ are unmarked. The guarantee for edges avoiding $H$ therefore requires the decoder to recover this edge as well.

\section{Discussion}
Two vertices can be certified to lie in the same component even when the decoder cannot exhibit a path between them. For example, rejection of the anchor test proves that no component separates the two vertices. Lemma~\ref{lem:finish} gives a second use of the same idea. Once a pass ends without a merge, the sketch equations exclude every edge between blocks. Together with the invariant that each block lies within one component, this proves that the component partition is complete.

Two natural resource questions remain. Can polynomial preprocessing and decoding both be obtained with strictly polylogarithmic overhead at exponent $7/4$? Can the temporary workspace of a polynomial decoder be made comparable to the message size? The explicit lossless probes account for the subpolynomial factor in the message length. The dense rational matrices used during decoding account for much of the temporary storage. The method does not address the full $f$-dependent tradeoff in~\cite{PT} or close the gap to the $\widetilde\Omega(n^{3/2})$ lower bound.

\section*{Acknowledgements}
This work was supported in part by a grant of access to OpenAI models through the ChatGPT for Academic Researchers program.

We used OpenAI's GPT-6.3 Astra and Codex extensively to develop the algorithm and proofs, search the literature, draft the manuscript, formalize the arguments in Lean, and write and run the finite checks.

\end{document}